\documentclass[aps,pra,twocolumn,showpacs,superscriptaddress,floatfix]{revtex4-1}
\usepackage{array}
\usepackage{graphicx,amsmath,amssymb}
\usepackage[usenames]{color}
\usepackage[dvipsnames]{xcolor}
\usepackage[colorlinks=true,linkcolor=blue,anchorcolor=blue,citecolor=blue,urlcolor=blue]{hyperref}
\usepackage{placeins}
\begin{document}
\preprint{APS/123-QED}
\title{Two-photon blockade in ultrastrong-coupling regime: Cascade decay dispensable}

\author{Hang-Hang Han}
\affiliation{School of Physical Science and Technology, Lanzhou University, Lanzhou 730000, China}
\affiliation{Lanzhou Center for Theoretical Physics, Lanzhou University, Lanzhou 730000, China}

\author{Zu-Jian Ying}
\email{Corresponding author: yingzj@lzu.edu.cn}
\affiliation{School of Physical Science and Technology, Lanzhou University, Lanzhou 730000, China}
\affiliation{Lanzhou Center for Theoretical Physics, Lanzhou University, Lanzhou 730000, China}

\begin{abstract}
We investigate the origin of two-photon blockade (TPB) under resonant single-polariton driving in an atom-cavity system in the ultrastrong-coupling regime (UCR). TPB is identified from the equal-time correlation functions (ETCFs) by two-photon bunching accompanied by three-photon antibunching. Conventionally this effect in the UCR has been attributed to opening of the cascade decay (CD) from the upper to the lower single-polariton dressed state (SPDS), since the cascade transition rate, the lower SPDS population, and the ETCFs increase together at the same coupling strength. However, we demonstrate an unconventional view: The CD is in fact dispensable for the TPB in the UCR. To reveal this disassociation of the CD and TPB, the Hamiltonian is left unchanged and only the decay transition rate between the two SPDSs is removed. The lower SPDS population then collapses, whereas the TPB region remains unaffected and its boundaries shift only slightly as the decay transition rate is reduced continuously to zero. Moreover, in the same CD removing, the delay-time correlation functions still satisfy the delay-time criteria for TPB. On the other hand, we find that removing the output-field matrix elements in the steady state will destroy the blockade over this region, either with CD channel retained or not. The TPB therefore depends on the virtual processes carried by the output-field matrix elements and does not require dissipative population of the lower SPDS. Our results renew the insight for the origin and essence of the TPB and may relax the environmental conditions in generating the TPB.
\end{abstract}

\maketitle

\section{Introduction}

Light-matter interactions~\cite{Rabi-Braak,Eckle-Book-Models,JC-Larson2021} possess extensive relevance in contemporary quantum physics, providing fundamental models as building blocks to quantum information and quantum
computation~\cite{Diaz2019RevModPhy,Romero2012,Stassi2020QuComput,Stassi2018,Macri2018},
manifesting quantum phase transitions for critical quantum metrology~\cite{Garbe2020,Montenegro2021-Metrology,Chu2021-Metrology,Garbe2021-Metrology,Ilias2022-Metrology, Ying2022-Metrology,Gietka2023PRL-Squeezing,YangZheng2023SciChina,Hotter2024-Metrology,Alushi2024PRL,Mukhopadhyay2024PRL,Mihailescuy2024,
Ying-Topo-JC-nonHermitian-Fisher,*Ying-Topo-JC-nonHermitian-Fisher-Cover,Ying-g2hz-QFI-2024,*Ying-g2hz-QFI-2024-Cover,
Ying-g1g2hz-QFI-2025,Ying2025g2A4,*Ying2025g2A4-Cover,Ying-g2Stark-QFI-2025,Gietka2025PRL100802,Mihailescu2025CQMtutorial,QiaoFeng2026SpinSqueeze,QiuYi2025gA2,QiaoFeng2016AsymPolaron},
exhibiting universal scaling to bridge to condensed matter~\cite{LiuM2017PRL,Irish2017,Kockum2019NRP}, and connected to nanowires~\cite{Ying2026GeometricRabi,Nagasawa2013Rings,Ying2016Ellipse,Ying2017curvedSC,Ying2020PRR,Gentile2022NatElec}
and cold atoms~\cite{LinRashbaBECExp2013Review,LinRashbaBECExp2011,LiuYing02025exoticSOC2Ring,*LiuYing02025exoticSOC2Ring-Cover,LiuYing02025KaleidoscopeDDI} by geometric effects~\cite{Ying2026GeometricRabi} and spin-orbit coupling~\cite{Ying2026GeometricRabi,Ying-2021-AQT,*Ying-2021-AQT-Cover,Ying-gapped-top,Ying-Stark-top,*Ying-Stark-top-Cover,Ying-Spin-Winding,*Ying-Spin-Winding-Cover,Ying-JCwinding}.
The experimental progresses~\cite{Diaz2019RevModPhy,Kockum2019NRP,PRX-Xie-Anistropy,
Qin-ExpLightMatter-2018,WangYouJQ2023DeepStrong,Qin2024PhysRep,LiPengBo-Magnon-PRL-2024} and the theoretical efforts~\cite{PRX-Xie-Anistropy,Braak2011,Boite2020} have rendered light-matter coupling systems~\cite{Eckle-Book-Models,JC-Larson2021} to be an ideal platform and test ground for the developments of quantum technologies and theories~\cite{Braak2011,Solano2011,Boite2020,Liu2021AQT,
Ashhab2013,Ying2015,Liu2021AQT,Hwang2015PRL,Hwang2016PRL,Irish2017,
Ying-g2hz-QFI-2024,*Ying-g2hz-QFI-2024-Cover,Ying-g1g2hz-QFI-2025,Ying2025g2A4,*Ying2025g2A4-Cover,Ying-g2Stark-QFI-2025, LiuM2017PRL,Ying-2018-arxiv,Ying2020-nonlinear-bias,Ying-2021-AQT,*Ying-2021-AQT-Cover, Ying-gapped-top, Ying-Stark-top,*Ying-Stark-top-Cover, Ying-Spin-Winding,*Ying-Spin-Winding-Cover, Ying-JCwinding,Ying-Topo-JC-nonHermitian,*Ying-Topo-JC-nonHermitian-Cover,Ying-Topo-JC-nonHermitian-Fisher,*Ying-Topo-JC-nonHermitian-Fisher-Cover,Ying-gC-by-QFI-2024, Grimaudo2022q2QPT,Grimaudo2023-Entropy,Grimaudo2024PRR,Zhu2024PRL,DeepStrong-JC-Huang-2024,PengJie2019,Padilla2022,Gao2022Rabi-dimer,GaoXL2025SPT,QiuYi2025gA2, Garbe2020,Montenegro2021-Metrology,Chu2021-Metrology,Garbe2021-Metrology,Ilias2022-Metrology, Ying2022-Metrology,YangZheng2023SciChina,Gietka2023PRL-Squeezing,Hotter2024-Metrology,Alushi2024PRL,Mukhopadhyay2024PRL,Mihailescuy2024, Ying-Topo-JC-nonHermitian-Fisher,*Ying-Topo-JC-nonHermitian-Fisher-Cover,Ying-g2hz-QFI-2024,*Ying-g2hz-QFI-2024-Cover, Ying-g1g2hz-QFI-2025,Ying2025g2A4,*Ying2025g2A4-Cover,Ying-g2Stark-QFI-2025,Gietka2025PRL100802,Mihailescu2025CQMtutorial,QiuYi2025gA2, Bera2014Polaron, CongLei2017,CongLei2019,ChenQH2012, Braak2019Symmetry, Wolf2012,FelicettiPRL2020,Felicetti2018-mixed-TPP-SPP,Felicetti2015-TwoPhotonProcess,Simone2018,Alushi2023PRX, Irish2014,Irish-class-quan-corresp, PRX-Xie-Anistropy,Batchelor2015,XieQ-2017JPA, e-collpase-Garbe-2017,e-collpase-Duan-2016,Rico2020, Li2020conical,Ma2020Nonlinear,ZhengHang2017,Zheng2017,Yan2023-AQT,Chen-2021-NC,Liu2015, ChenGang2011-GVM,
ChenGang2012,FengMang2013,HiddenSymMangazeev2021,HiddenSymLi2021,HiddenSymBustos2021,Casanova2018npj,JC-Larson2021,Ulstrong-JC-2,Eckle-2017JPA,*Eckle-2017JPA-b, Stark-Grimsmo2013,Stark-Grimsmo2014,Lu-2018-1,Xie2019-Stark,Stark-Cong2020,Cong2022Peter,Qin-ExpLightMatter-2018,
LiPengBo-Magnon-PRL-2024,PengJ2021PRL,Gao2022Rabi-aniso,QiaoFeng2026SpinSqueeze,KuangLM2024AQT,
WangYouJQ2023DeepStrong,PengXHPRL2024RabiNMR,
QiaoFeng2016AsymPolaron,
Boite2016-Photon-Blockade,Ridolfo2012-Photon-Blockade,LiaoJQ2020BlockadeJC,Ma2026PRL-Strong-2PB,Felicetti2026PRXQuantumBlockade,ZhouPRL2025UnivPhoBlkd, Carmichael1985,Birnbaum2005,CHEN2005PLA103,Shamailov2010,Liew2010,Hamsen2017,Garziano2017,Flayac2017,
FengLJ2021TPB,Kudlaszyk2019PRATPB,QianBin2018praTPB,Miranowicz2013praTPB,
Han2026WeakTPB,Ying2026StarkTPB}.
In particular, the entrance into the era of ultrastrong couplings~\cite{Ciuti2005EarlyUSC,Aji2009EarlyUSC,Diaz2019RevModPhy,Kockum2019NRP,Wallraff2004,Gunter2009,Niemczyk2010,
Peropadre2010,FornDiaz2017,Forn-Diaz2010,Scalari2012,Xiang2013,Yoshihara2017NatPhys,Kockum2017,Bayer2017DeepStrong,Qin2024PhysRep,Ulstrong-JC-2,
WangYouJQ2023DeepStrong,DeepStrong-JC-Huang-2024}
has enabled explorations of photon blockade~\cite{Boite2016-Photon-Blockade,Ridolfo2012-Photon-Blockade,LiaoJQ2020BlockadeJC,Ma2026PRL-Strong-2PB,Felicetti2026PRXQuantumBlockade,ZhouPRL2025UnivPhoBlkd, Carmichael1985,Birnbaum2005,CHEN2005PLA103,Shamailov2010,Liew2010,Hamsen2017,Garziano2017,Flayac2017,Han2026WeakTPB,Ying2026StarkTPB,
Hamsen2017,Garziano2017,Flayac2017,FengLJ2021TPB,Kudlaszyk2019PRATPB,QianBin2018praTPB,Miranowicz2013praTPB} in the ultrastrong-coupling regime.

In fact, photon blockade~\cite{Boite2016-Photon-Blockade,Ridolfo2012-Photon-Blockade,LiaoJQ2020BlockadeJC,Ma2026PRL-Strong-2PB,Felicetti2026PRXQuantumBlockade,ZhouPRL2025UnivPhoBlkd, Carmichael1985,Birnbaum2005,CHEN2005PLA103,Shamailov2010,Liew2010,Hamsen2017,Garziano2017,Flayac2017,Han2026WeakTPB,Ying2026StarkTPB,
Hamsen2017,Garziano2017,Flayac2017,FengLJ2021TPB,Kudlaszyk2019PRATPB,QianBin2018praTPB,Miranowicz2013praTPB}
is one of the clearest demonstrations for manipulation of light at the level
of individual quanta.
One-photon blockade (OPB) is the suppression of subsequent photon arrivals after a first photon has entered a strongly nonlinear resonator~\cite{Birnbaum2005,Imamoglu1997,Verger2006}. Its multiphoton extensions, two-photon blockade (TPB) and three-photon blockade, are identified from the equal-time intensity correlation functions $g^{(n)}(0)$ and provide a route to photon-pair and photon-triplet sources~\cite{Miranowicz2013praTPB,Hamsen2017,Kubanek2008,Kowalewska2019}. In cavity and circuit quantum electrodynamics the same physics is expressed in the dressed-state basis obtained by diagonalizing the coupled light-matter Hamiltonian~\cite{Verger2006,Hartmann2006}.
Indeed, the OPB and higher-order blockade have been analyzed~\cite{Carmichael1985,Birnbaum2005,LiaoJQ2020BlockadeJC,ZhouPRA2021nPB,Shamailov2010,Hamsen2017,Liew2010,Flayac2017}
in the Jaynes-Cummings (JC) regime~\cite{JC-model,JC-Larson2021} where the
coupling is weak and counter-rotating terms are negligible, while in the ultrastrong coupling regime the transition from OPB to TPB
has been found~\cite{Ma2026PRL-Strong-2PB} and in deep-strong couplings a revival of photon blockade has been revealed~\cite{Boite2016-Photon-Blockade}.
Recently, a novel TPB window~\cite{Han2026WeakTPB,Ying2026StarkTPB} between unblockaded region and OPB region is also discovered in the intermediate regime with linear strong-coupling~\cite{Han2026WeakTPB} and dramatically broadened and enhanced by Stark nonlinear coupling~\cite{Ying2026StarkTPB}.

A particularly fascinating aspect is that TPB have diverse origins~\cite{Ma2026PRL-Strong-2PB,ZhouPRL2025UnivPhoBlkd,Flayac2017,Han2026WeakTPB,Ying2026StarkTPB}, sometimes even occurring in opposite situations~\cite{Ma2026PRL-Strong-2PB,Han2026WeakTPB,Ying2026StarkTPB}. Conventional TPB occurs with open
cascade decay (CD)~\cite{Ma2026PRL-Strong-2PB,Han2026WeakTPB}, while unconventional TPB occurs in destructive quantum interference among multi-paths~\cite{ZhouPRL2025UnivPhoBlkd,Flayac2017}. The TPB discovered in the intermediate coupling regime arises in
the situation of closed CD, contributing another kind of unconventional TPB~\cite{Han2026WeakTPB,Ying2026StarkTPB} with different mechanism from the standard unconventional TPB~\cite{ZhouPRL2025UnivPhoBlkd,Flayac2017}.
Indeed, when the system enters the ultrastrong-coupling regime~\cite{Ciuti2005EarlyUSC,Aji2009EarlyUSC,Diaz2019RevModPhy,Kockum2019NRP,Wallraff2004,Gunter2009,Niemczyk2010,
Peropadre2010,FornDiaz2017,Forn-Diaz2010,Scalari2012,Xiang2013,Yoshihara2017NatPhys,Kockum2017,Bayer2017DeepStrong,Qin2024PhysRep,Ulstrong-JC-2,
WangYouJQ2023DeepStrong,DeepStrong-JC-Huang-2024}, counter-rotating terms cannot be discarded, the excitation number~\cite{Garziano2016,Braak2019Symmetry,Ying-Topo-JC-nonHermitian,Ying-JCwinding} is not conserved and the output field is no longer proportional to the bare photon annihilation operator $a$~\cite{Ridolfo2012-Photon-Blockade,RidolfoPRL2013,Stassi2013}. Photon-blockade diagnostics must then be rebuilt from the positive-frequency component of the quadrature $\dot{X}^{+}$ that couples to the continuum~\cite{Ridolfo2012-Photon-Blockade,Boite2016-Photon-Blockade}.
Within this framework, a TPB has been predicted under resonant driving of the transition from the ground state $|\psi_0\rangle$ to the upper single-polariton dressed state (SPDS) $|\psi_{1+}\rangle$, once the normalized coupling exceeds $g/\omega_{0}\approx 0.27$~\cite{Ma2026PRL-Strong-2PB}. This onset of TPB has been attributed to the opening of the CD $|\psi_{1+}\rangle\to|\psi_{1-}\rangle\to|\psi_0\rangle$, where $|\psi_{1-}\rangle$ is the lower SPDS. Intuitively, the stated grounds seem quite reasonable: the decay transition rate $\Gamma_{1+,1-}$ of $|\psi_{1+}\rangle\to|\psi_{1-}\rangle$, the population of $|\psi_{1-}\rangle$, and the equal-time correlation functions increase together around the same coupling strength~\cite{Ma2026PRL-Strong-2PB,Han2026WeakTPB,Ying2026StarkTPB}. However, the association of the TPB and the CD unexpectedly does not appear in the new kind of unconventional TPB in the strong-coupling regime as there the CD is closed~\cite{Han2026WeakTPB,Ying2026StarkTPB}. Such opposite CD situations and sharp contrast raise a question:  Whether the CD is indispensable in the ultrastrong coupling regime?

In the present work, we address this issue and demonstrate an unconventional view: The CD is actually dispensable for the TPB in the ultra-coupling regime; As a matter of fact, the TPB in this regime can still occur without the CD. To track the influence of the CD in the ultra-coupling regime we keep the Hamiltonian and the drive unchanged, while the decay rate $\Gamma_{1+,1-}$ is removed or continuously tuned off. In this process, the population of $|\psi_{1-}\rangle$, which is the key fingerprint of the CD,
collapses accordingly, however the TPB region still survives and its boundaries shift only slightly. Such a disassociation of the CD
and TPB is extended to the delay time TPB as the delay-time correlation functions still fulfill the delay-time criteria for TPB. Furthermore, by setting selected matrix elements of $\dot{X}^{+}$ to zero in the steady state, which leads to collapse of the TPB, we conclude that the TPB is decided by the virtual processes carried by the matrix elements of the output field. Our results renew the insight for the origin of the TPB.

The paper is organized as follows.
Section~\ref{sec:model} defines the Hamiltonian, the dressed master equation, and the equal-time and delay-time correlation functions of the output field.
Section~\ref{sec:cascade} reveals that the CD is dispensable by removing the decay transition rate $\Gamma_{1+,1-}$ and examining the equal-time conditions together with the population of $|\psi_{1-}\rangle$. The delay-time TPB is also shown to be unaffected.
Section~\ref{sec:xdot} shows that the TPB and its transitions are essentially determined by virtual processes represented by the output field matrix elements, via setting selected matrix elements to zero on the steady state. Section~\ref{sec:conclusions} summarizes the conclusions.

\section{Model and TPB theory}
\label{sec:model}

\subsection{Hamiltonian and master equation}

We use the generalized quantum Rabi Hamiltonian $H_{0}$ with driving $H_{\mathrm{d}}$
\begin{eqnarray}
\label{eq:H}
H_{0}&=&
\omega_{c}a^{\dagger}a
+\omega_{q}\sigma^{+}\sigma^{-}
+g(a+a^{\dagger})
(\cos\theta\,\sigma_{z}-\sin\theta\,\sigma_{x}),
\nonumber\\
H_{\mathrm{d}}&=&
\Omega\cos(\omega_{d}t)\,(a+a^{\dagger}),
\end{eqnarray}
where we have set $\hbar=1$. $H_{0}$ describes a flux qubit coupled to a bosonic resonator mode in both transverse and longitudinal directions~\cite{Bourassa2009,Niemczyk2010,Diaz2019RevModPhy,Ridolfo2012-Photon-Blockade,Ma2026PRL-Strong-2PB}.
Here $a$ ($a^\dagger$) is the annihilation (creation) operator of the resonator mode,  $\sigma^{\pm}$ and $\sigma_{z,x}$  are Pauli operators of the qubit.
The coupling-direction mixing angle $\theta$ is set by the flux bias. For $\theta=(2m+1)\pi/2$, the Hamiltonian possesses the parity symmetry~\cite{Deppe2008,Braak2019Symmetry,Ying2020-nonlinear-bias}.  For the value $\theta=0.3\pi$ used in this work, the parity symmetry is broken, allowing dissipative transitions that were previously forbidden by parity symmetry to acquire non-zero matrix elements.

To correctly describe the dissipation in the ultrastrong-coupling regime ($0.1\omega_0<g<1.0\omega_0$), we work entirely in the dressed-state basis obtained from the full $H_0$. The full Hamiltonian $H_0$ (including counter-rotating terms) is exactly diagonalized in a large Fock space to obtain the dressed eigenstates $|\psi_j\rangle$ and eigenenergies $E_j$ satisfying $H_0 |\psi_j\rangle = E_j |\psi_j\rangle$. We label the ground state as $|\psi_0\rangle$, the lower SPDS as $ |\psi_{1-}\rangle$, and the upper SPDS as $ |\psi_{1+}\rangle$. The relevant transition frequencies are denoted $\Delta_{jk} = E_j - E_k$.

The Lindblad master equation takes the form~\cite{Lindblad1976,Gorini1976}
\begin{equation}
\dot{\rho} = -i [H, \rho] + \sum_{c = a,\sigma^-} \mathcal{L}_c[\rho]+\mathcal{L}_{deph}[\rho],
\label{Lindblad}
\end{equation}
where $\mathcal{D}[L]\rho $ is the standard Lindblad dissipator in the dressed basis~\cite{Ridolfo2012-Photon-Blockade,Felix2011DressedPicture}.
The second term in Eq.~\eqref{Lindblad} represents the dissipator
\begin{equation}
\mathcal{L}_c[\rho] = \sum_{j,k> j} \Gamma_{jk}^c \mathcal{D}\bigl[|\psi_j\rangle\langle\psi_k|\bigr] \rho,
\end{equation}
with the decay transition rates
\begin{equation}
\Gamma_{jk}^c = \gamma_c \frac{|\Delta_{jk}|}{\omega_0} |C_{jk}^{(c)}|^2. \label{eq:t10}
\end{equation}
Here, $\gamma_c$ is the bare decay rate of operator $c$ and the matrix elements are defined as
\begin{equation}
C_{jk}^{(c)} = -i \langle \psi_j | (c - c^\dagger) | \psi_k \rangle \quad (c = a, \sigma^-). \label{Eq-Cjk}
\end{equation}
The last term in Eq.~\eqref{Lindblad} denotes the qubit dephasing
\begin{equation}
\mathcal{L}_{\rm deph}[\rho] = \sum_j \Gamma_j^{\rm deph} \mathcal{D}[|\psi_j\rangle\langle \psi_j|]\rho,
\end{equation}
where $  \Gamma_j^{\rm deph} = \gamma_{\rm deph} \big|\langle \psi_j|\sigma_z|\psi_j\rangle\big|  $.

Throughout this work the driving frequency is tuned to the single-polariton resonance $\omega_{d}=E_{1+}-E_{0}$, i.e., to resonant excitation from the ground state $|\psi_0\rangle$ to the upper SPDS $|\psi_{1+}\rangle$.
The remaining parameters are set as $\omega_{c}=\omega_{q}=\omega_{0}$, $\theta=0.3\pi$, $\Omega=10^{-3}\omega_{0}$, and $\gamma_{a}=\gamma_{\sigma^{-}}=10^{-2}\omega_{0}$~\cite{Ma2026PRL-Strong-2PB,Han2026WeakTPB}.
The figures in the main text additionally include a weak dressed-state dephasing rate $\gamma_{deph}=5\times10^{-3}\omega_{0}$, which is not included in the master equation of Ref.~\cite{Ma2026PRL-Strong-2PB}; the corresponding scans with $\gamma_{deph}=0$ are supplementarily given in Appendix~\ref{app:dephasing}, and the population of $|\psi_{1-}\rangle$ at $\gamma_{\rm deph}=0$ is given in Appendix~\ref{app:Pdephasing}.
The driven dissipative state is obtained from the Floquet-Markov steady state of
$H_{0}+H_{\mathrm{d}}$
in the truncated dressed space~\cite{Johansson2012,Johansson2013}.

\subsection{Output field and TPB criteria}
\label{sec:TPB-criteria}

The TPB is identified from the equal-time correlation functions of the
output field~\cite{Boite2016-Photon-Blockade,Ridolfo2012-Photon-Blockade,LiaoJQ2020BlockadeJC,
Ma2026PRL-Strong-2PB,Hamsen2017,Garziano2017,Han2026WeakTPB,Ying2026StarkTPB}. In the
ultrastrong-coupling regime, the output field is no longer proportional to
the bare resonator operator $a$, and the correlation functions are evaluated
from the positive-frequency component of the output quadrature~\cite%
{Ridolfo2012-Photon-Blockade}.

Indeed, the cavity field quadrature $X=-i(a-a^{\dagger })$ can be separated
into the positive-frequency and negative-frequency parts $X=X^{+}+X^{-}$.
Capacitive coupling to a waveguide maps the outgoing field onto the
positive-frequency component, so that the derivative of the
positive-frequency component $\dot{X}^{+}(t)$ relates the input and output
fields by~\cite{Ridolfo2012-Photon-Blockade}
\begin{equation}
a_{\mathrm{out}}(t)=a_{\mathrm{in}}(t)-i\Upsilon \dot{X}^{+}(t),
\label{Eq-input-ouput}
\end{equation}
where $\Upsilon $ is the waveguide coupling coefficient. In the
dressed-state picture, the $\dot{X}^{+}(t)$ can be obtained by
\begin{equation}
\dot{X}^{+}=-i\sum_{j,k>j}(E_{k}-E_{j})X_{jk}\,\lvert \psi _{j}\rangle
\langle \psi _{k}\rvert ,  \label{eq:Xdot}
\end{equation}
where $X_{jk}=\langle \psi _{j}\rvert X\lvert \psi _{k}\rangle $. According
to the input--output relation~\eqref{Eq-input-ouput}, for input fields in
vacuum the $n$th-order equal-time correlation functions or correlators
of the output field are equal to
\begin{equation}
g^{(n)}(0)=\frac{\langle \dot{X}^{-n}\dot{X}^{+n}\rangle }{\langle \dot{X}
^{-}\dot{X}^{+}\rangle ^{n}}.  \label{eq:gn}
\end{equation}%
The corresponding delay-time correlation functions are formed from the
output intensity $\hat{n}(t)=\dot{X}^{-}(t)\dot{X}^{+}(t)$ in the standard
way~\cite{Hamsen2017,Kowalewska2019},
\begin{equation}
g^{(n)}(\tau _{1},\tau _{2},\ldots ,\tau _{n-1})=\frac{\langle {:}\hat{n}(0)%
\hat{n}(\tau _{1})\cdots \hat{n}(\tau _{n-1}){:}\rangle }{\langle \hat{n}%
\rangle ^{n}}.  \label{eq:gnt}
\end{equation}

The characteristics of TPB are two-photon bunching and three-photon
antibunching~\cite{Miranowicz2013praTPB,Hamsen2017} which are described by
the equal-time correlation functions and requires
\begin{equation}
g^{(2)}(0)>1\qquad \text{and}\qquad g^{(3)}(0)<1  \label{eq:2pb}
\end{equation}%
in equal-time TPB. These conditions compare the equal-time correlation functions with
unity. The delay-time correlation functions provide information about the
temporal evolution of the blockade rather than only its instantaneous
strength. In delay-time TPB~\cite{Hamsen2017,Ma2026PRL-Strong-2PB,Ying2026StarkTPB}, the
correlation functions are compared with their zero-delay values instead of
unity: $g^{(2)}(\tau )$ is peaked at $\tau =0$, while $g^{(3)}(\tau
,\tau ^{\prime })$ and $g^{(3)}(0,\tau ^{\prime })$ are minimized at
vanishing delay,
\begin{equation}
\begin{split}
g^{(2)}(\tau)&<g^{(2)}(0),\\
g^{(3)}(\tau,\tau')&>g^{(3)}(0,0),\qquad g^{(3)}(0,\tau')>g^{(3)}(0,0).
\label{eq:2pbt}
\end{split}
\end{equation}
which indicate that both the two-photon bunching and three-photon
antibunching have a relaxation time. If Eq.~\eqref{eq:2pb} holds while Eq.~\eqref{eq:2pbt}
does not, the equal-time criterion still identifies a TPB at
the instantaneous time, whereas the delay-time TPB needs fulfilling of both
criteria~\eqref{eq:2pb} and \eqref{eq:2pbt}.

Conventionally, the onset of the equal-time conditions Eq.~\eqref{eq:2pb}
under resonant single-polariton driving has been attributed to the opening
of the CD from the upper to the lower SPDS~\cite{Ma2026PRL-Strong-2PB,Han2026WeakTPB,Ying2026StarkTPB}.
Here $\Gamma_{1+,1-}$ denotes the decay transition
rate of $|\psi_{1+}\rangle\to|\psi_{1-}\rangle$ in the dressed master
equation Eq.~\eqref{eq:t10}. The attribution rests on the simultaneous
increase, at the same coupling strength, of the decay transition rate
$\Gamma_{1+,1-}$, the population of the lower SPDS $|\psi_{1-}\rangle$, and
the equal-time correlation functions.

\section{Surviving TPB in removal of the decay transition rate $\Gamma_{1+,1-}$ }
\label{sec:cascade}

In this Section we first track the role of CD by modifying only the decay rate $\Gamma_{1+,1-}$ while leaving system Hamiltonian $H_{0}$, the drive $H_{d}$, and all other dressed transition rates unchanged.

\subsection{Unaffected equal-time TPB}

\begin{figure}[t]
\centering
\includegraphics[width=0.88\linewidth]{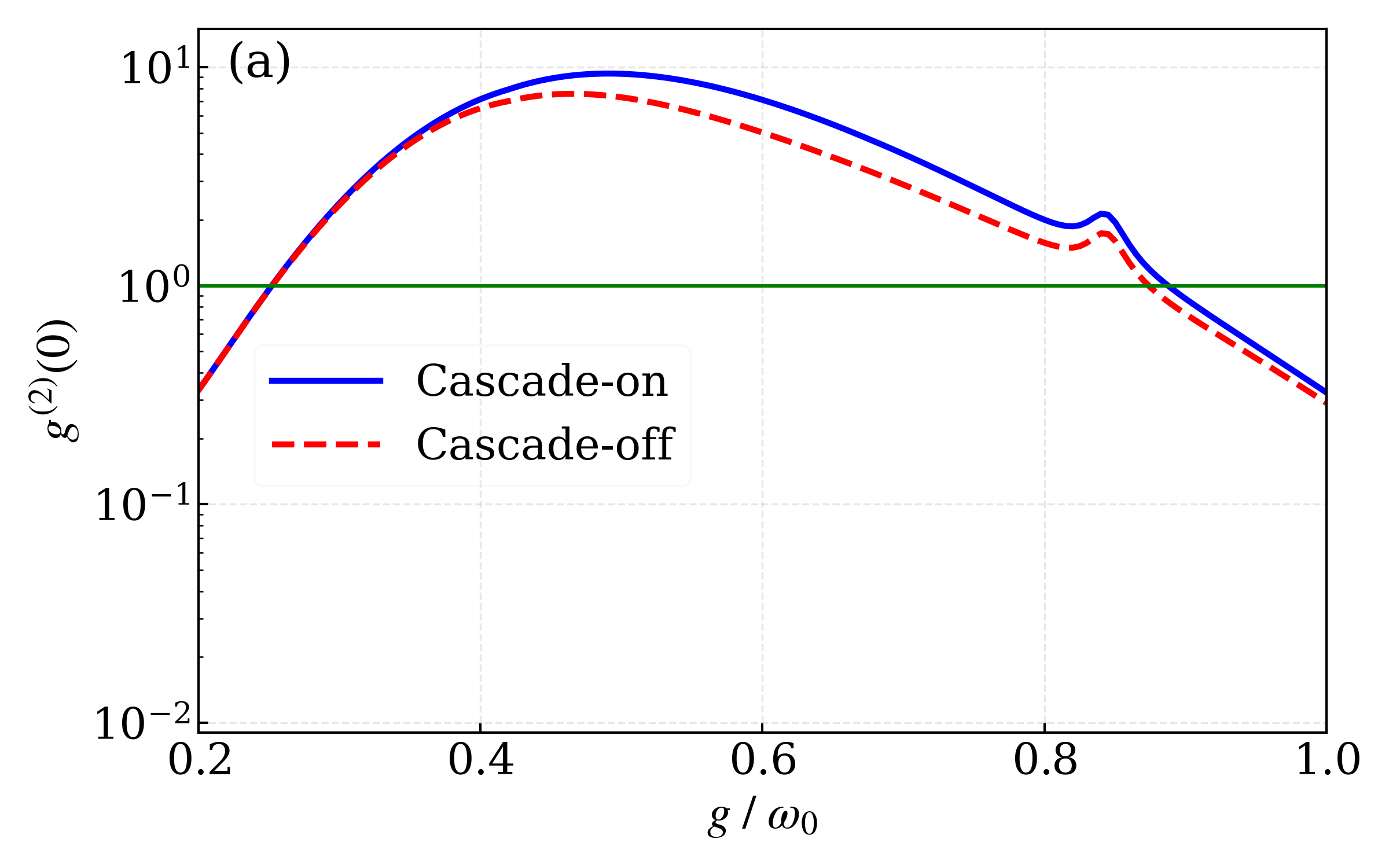}
\includegraphics[width=0.88\linewidth]{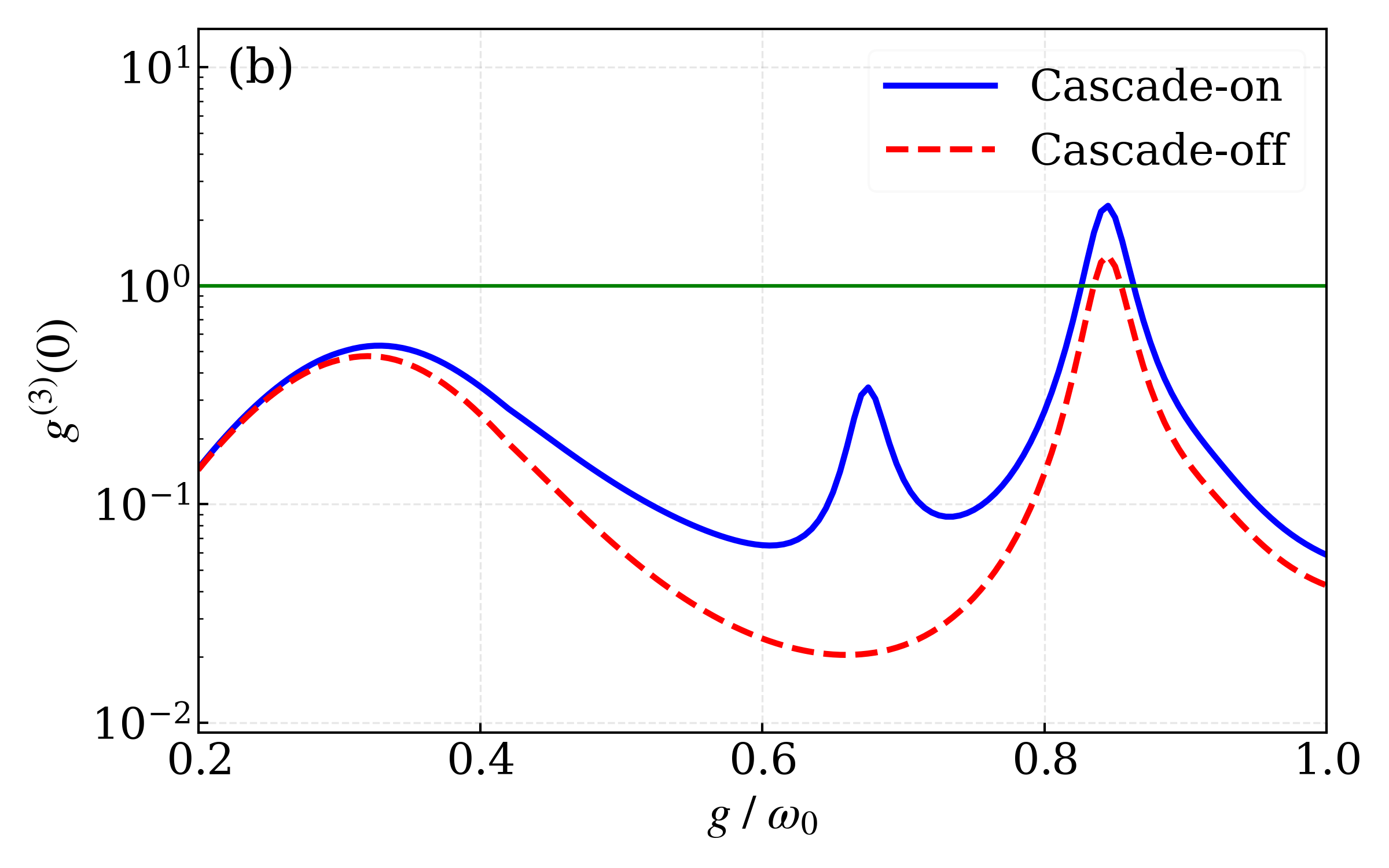}
\caption{{\sl Surviving two-photon blockade (TPB) in removal of cascade decay (CD).}  Equal-time correlation functions $g^{(2,3)}(0)$ of the output field versus coupling $g$ at the single-polariton resonant driving $\omega_{d}=E_{1+}-E_{0}$:
(a)~$g^{(2)}(0)$ and (b)~$g^{(3)}(0)$ with $\Gamma_{1+,1-}$ retained (solid) and removed (dashed).
The horizontal line marks the Poissonian value $1$.
The parameters are given in Sec.~\ref{sec:model}.
\label{fig:equal}}
\end{figure}
Figures~\ref{fig:equal} shows the equal-time correlation functions $g^{(2)}(0)$ [panel (a)] and $g^{(3)}(0)$ [panel (b)] at the single-polariton resonance $\omega_{d}=E_{1+}-E_{0}$. With the transition rate $\Gamma_{1+,1-}$ retained, $g^{(2)}(0)$ crosses unity near $g/\omega_{0}\approx0.27$ in the ultrastrong coupling regime and thereafter manifests two-photon bunching, while $g^{(3)}(0)$ remains below unity and exhibits three-photon antibunching. These conditions meet the criteria of equal-time TPB in Eq.~\eqref{eq:2pb}.

Since the TPB in the ultrastrong coupling regime is attributed to the opening of the CD, it is natural to expect that closing the CD should ruin and even destroy the TPB. However, to our surprise, after $\Gamma_{1+,1-}$ is turned off, the two-photon bunching and three-photon antibunching persist over the same coupling range. In fact, both the correlation functions only move slightly below the curves obtained with $\Gamma_{1+,1-}$ retained, with the coupling range of TPB remaining nearly unaffected. Indeed, around $g/\omega_{0}=0.83$, $g^{(2)}(0)$ and $g^{(3)}(0)$ both develop a local maximum, no matter whether $\Gamma_{1+,1-}$ is retained or removed. Here, $g^{(3)}(0)$ approaches or exceeds unity, so three-photon antibunching ceases and the point lies outside the TPB. The coupling range for the TPB extracted from Fig.~\ref{fig:equal} is therefore
\begin{equation}
\label{eq:window}
0.27\lesssim g/\omega_{0}\lesssim 0.83,
\end{equation}
nearly the same in both cases with $\Gamma_{1+,1-}$ in the CD retained and removed.

\subsection{Collapse of the lower SPDS population}

\begin{figure}[t]
\centering
\includegraphics[width=0.88\linewidth]{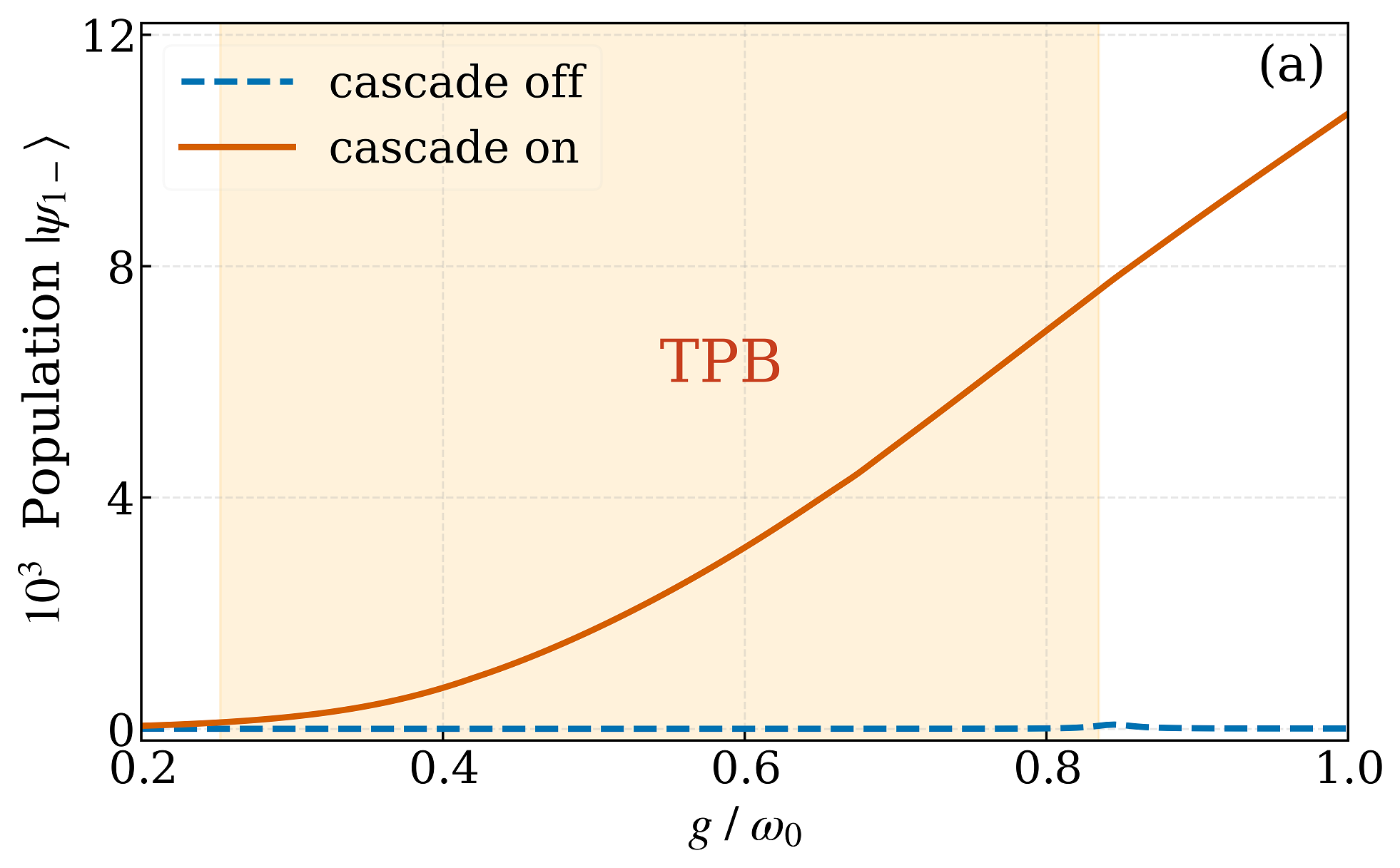}
\includegraphics[width=0.88\linewidth]{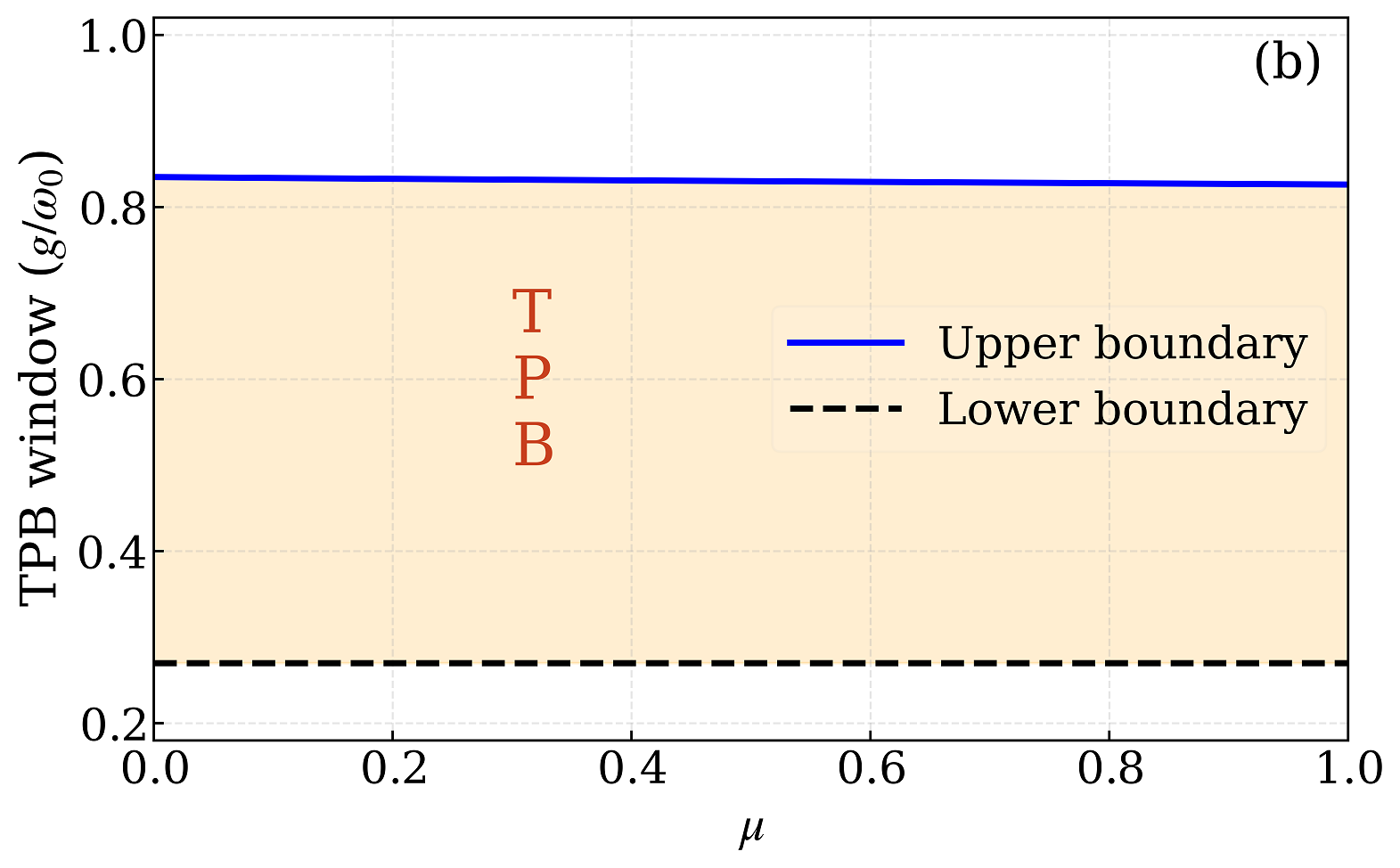}
\caption{{\sl Weak dependence of the TPB region on the decay transition rate $\Gamma_{1+,1-}$, irrespective of population collapse in the CD state $\lvert\psi_{1-}\rangle$.} (a)~Steady-state population of $\lvert\psi_{1-}\rangle$ with the decay transition rate $\Gamma_{1+,1-}$ retained (solid) and removed (dashed).
The shaded region is the TPB window in Eq.~\eqref{eq:window}.
(b)~Lower (solid) and upper (dashed) boundaries of the TPB window as functions of the scaling factor $\mu$ that continuously turns off $\Gamma_{1+,1-}$.
\label{fig:popmu}}
\end{figure}

Conventionally, the growing population $P_{1-}=\langle\psi_{1-}|\rho|\psi_{1-}\rangle$ in the lower SPDS $|\psi_{1-}\rangle$ in the CD is regarded as the fingerprint of the association between the CD and TPB in the ultrastrong-coupling regime. Indeed, as shown in Fig.~\ref{fig:popmu}(a), the lower SPDS is unpopulated before the TPB phase (shaded region), as indicated by the vanishing values of $P_{1-}$.  In the presence of the CD the onset of the TPB phase (shaded region) around $g/\omega_{0}\approx0.27$ is accompanied with the increasing population $P_{1-}$ (solid line). Accordingly, when we turn the CD off, the population $P_{1-}$ completely collapses, as demonstrated by the dashed line in Fig.~\ref{fig:popmu}(a).  Note here that, as afore-identified by the correlation functions, the TPB region remains almost the same, regardless of the population increasing or collapsing in the lower SPDS. Thus, we see that the finite population in the lower SPDS is not a necessary condition for the occurrence of the TPB in the ultrastrong coupling regime. The CD and the population in the lower SPDS can be disassociated from the TPB.

The above result is obtained is in the presence of dephasing with $\gamma_{\rm deph}\neq 0$, one may wonder about the influence of the dephasing. Nevertheless, the same collapse of $P_{1-}$ is obtained at $\gamma_{\rm deph}=0$ (see Appendix~\ref{app:Pdephasing}).

\subsection{Weak dependence of the TPB region on $\Gamma_{1+,1-}$}

The comparison above involves only the two limits in which $\Gamma _{1+,1-}$
is retained or removed. A continuous turning off $\Gamma _{1+,1-}$ may
provide a clearer demonstration for disassociation of the CD and the lower
SPDS population from the TPB. To track the effect of the CD in such a
continuous reduction we multiply $\Gamma _{1+,1-}$ by a scaling factor $\mu
\in \lbrack 0,1]$, interpolating between the two limits of Fig.~\ref%
{fig:equal}. Figure~\ref{fig:popmu}(b) shows the lower (dashed) and upper
(solid) edges of the TPB window in Eq.~\eqref{eq:window} as functions of $\mu $.
We see that both edges shift only very slightly as $\mu $ is varied.
The lower edge remains around $g/\omega _{0}\approx 0.27$ and the upper edge
near $g/\omega _{0}\approx 0.83$ throughout the tuning in $\mu \in \lbrack
0,1]$. If $\Gamma _{1+,1-}$ controlled the TPB, the TPB window would
manifest some variation of shrinking or expanding as $\mu \rightarrow 0$.
The little shift in the TPB\ edges shows that the TPB in the ultrastrong
coupling regime does not depend on $\Gamma _{1+,1-}$.

\begin{figure*}[t]
\centering
\includegraphics[width=0.88\linewidth]{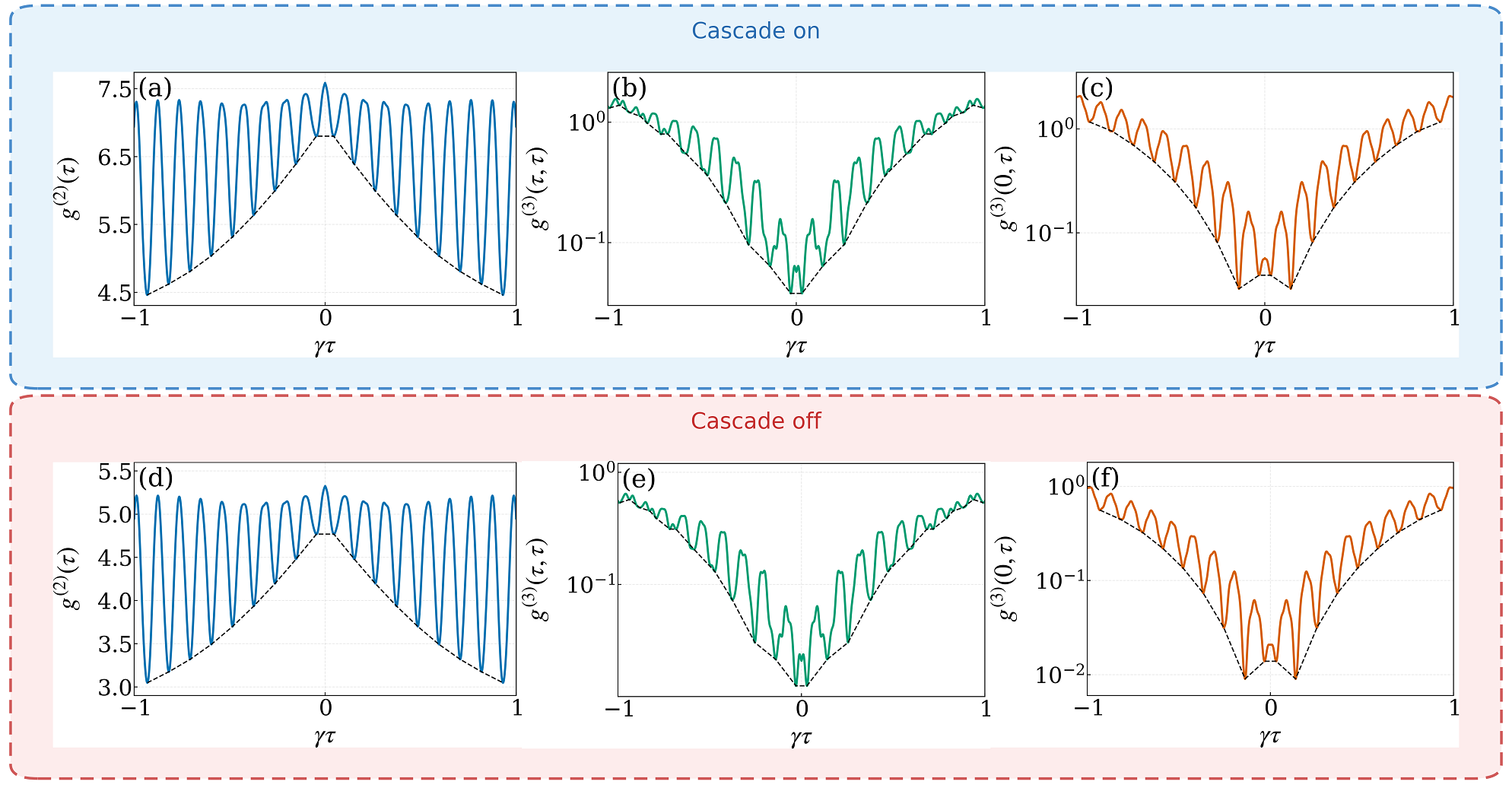}
\caption{{\sl Delay-time TPB unaffected by the CD.} Delay-time correlation functions of the output field at $g/\omega_{0}=0.6$ and $\omega_{d}=E_{1+}-E_{0}$.
Upper row: $\Gamma_{1+,1-}$ retained.
Lower row: $\Gamma_{1+,1-}$ removed.
(a),(d)~$g^{(2)}(\tau)$;
(b),(e)~$g^{(3)}(\tau,\tau)$ with $\tau=\tau'$;
(c),(f)~$g^{(3)}(0,\tau)$.
Dashed curves are envelopes of the local minima.
\label{fig:delay}}
\end{figure*}

\subsection{Persistence of delay-time TPB}
\label{sec:delay}

We also find that turning off the CD does not ruin the delay-time TPB
either. As mentioned in Sec.~\ref{sec:TPB-criteria}, the equal-time conditions Eq.~\eqref{eq:2pb} compare the correlation
functions with unity, while the delay-time criteria Eq.~\eqref{eq:2pbt}
compare the correlation functions with their zero-delay values~\cite{Hamsen2017,Ma2026PRL-Strong-2PB,Ying2026StarkTPB}.
We also evaluate and compare the
delay-time correlation functions with $\Gamma _{1+,1-}$ retained and with
$\Gamma _{1+,1-}$ removed, at a coupling inside the window Eq.~\eqref{eq:window}.

Figure~\ref{fig:delay} shows the delay-time correlation functions at $%
g/\omega _{0}=0.6$. For the third-order correlators we set $\tau =\tau
^{\prime }$, so that $g^{(3)}(\tau ,\tau )$ and $g^{(3)}(0,\tau )$ are
compared with $g^{(3)}(0,0)$ as in Eq.~\eqref{eq:2pbt}. The upper row is
computed with $\Gamma _{1+,1-}$ retained and the lower row with $\Gamma
_{1+,1-}$ removed. The delay-time correlation functions generally manifest
oscillations but the key feature is reflected by their envelopes (dashed
lines) which determine the relaxation trend. In both rows $g^{(2)}(\tau )$
is peaked at $\tau =0$, so that $g^{(2)}(\tau )<g^{(2)}(0)$. The zero-delay
value is lower in the lower row than in the upper row, but the peak remains.
In both rows $g^{(3)}(\tau ,\tau )$ and $g^{(3)}(0,\tau )$ are minimized at
vanishing delay, so that $g^{(3)}(\tau ,\tau )>g^{(3)}(0,0)$ and $%
g^{(3)}(0,\tau )>g^{(3)}(0,0)$. The delay-time criteria Eq.~\eqref{eq:2pbt}
therefore hold whether $\Gamma _{1+,1-}$ is retained or removed.

Thus, as a short summary for this section, by either completely switching off or continuously reducing the
decay rate $\Gamma _{1+,1-}$ we see that the TPB remains almost unaffected,
no matter the population in the lower SPDS follows the conventional signal
of growing or lies in the unconventional situation of collapsing. As a conclusion, the CD and
the population in the lower SPDS are indeed disassociated from the TPB, both for equal-time TPB and delay-time TPB.

\section{Collapse of TPB in Removal of output-field matrix elements}
\label{sec:xdot}

Since Section~\ref{sec:cascade} has excluded $\Gamma _{1+,1-}$ in the CD as
the controlling factor of the TPB, it is desirable to figure out which
factor is crucial to the formation of TPB. In this regards, we find that the
matrix elements of the output field $\dot{X}^{+}$ are actually responsible.
To see this point, $g^{(n)}(0)$ is evaluated in the steady state computed
with some selected matrix elements of $\dot{X}^{+}$ set to zero to track their influence on the correlation functions.

\subsection{Disappearance of equal-time TPB}
\label{sec:collapse-TPB-Mij}

\begin{figure}[t]
\centering
\includegraphics[width=0.88\linewidth]{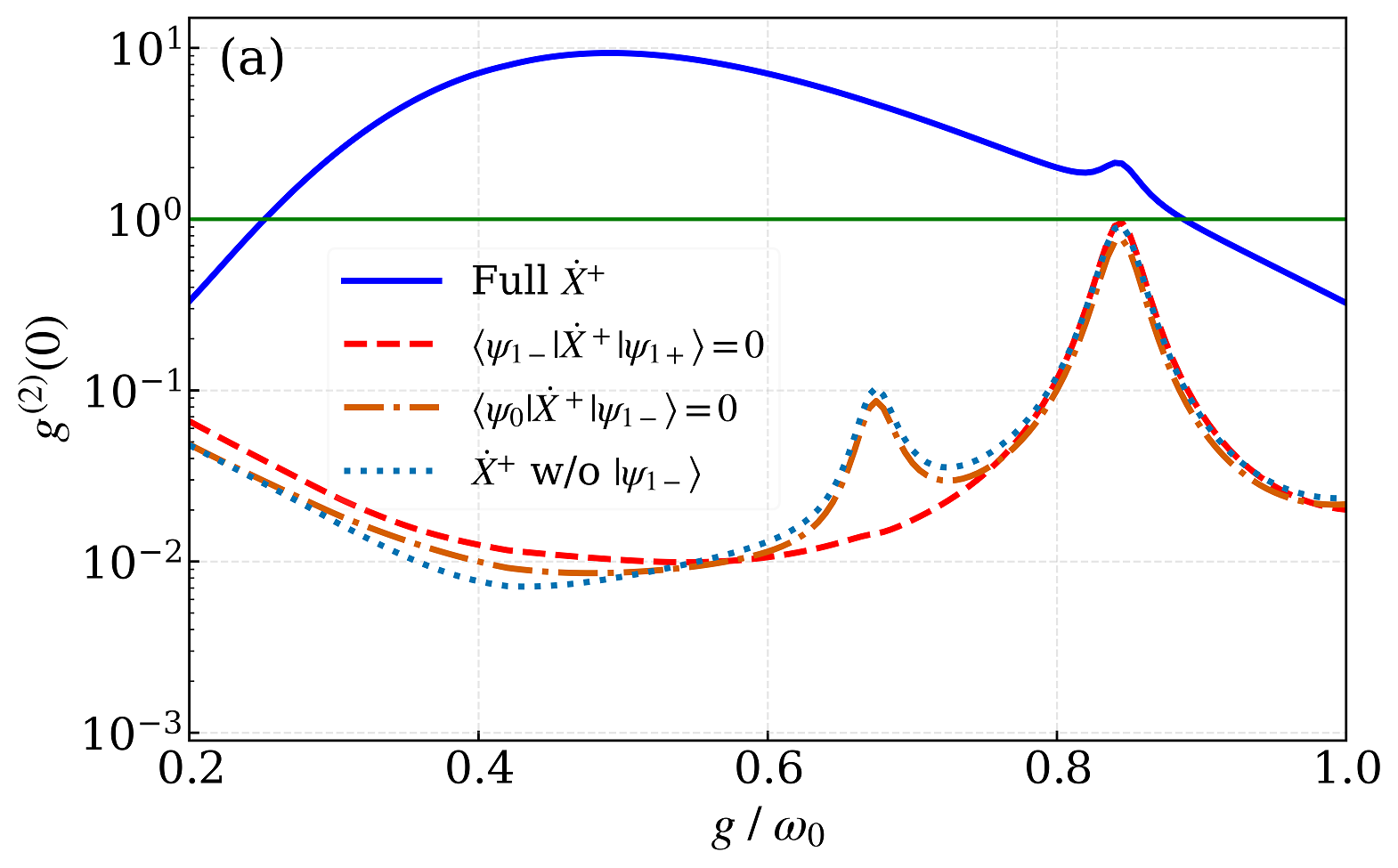}
\includegraphics[width=0.88\linewidth]{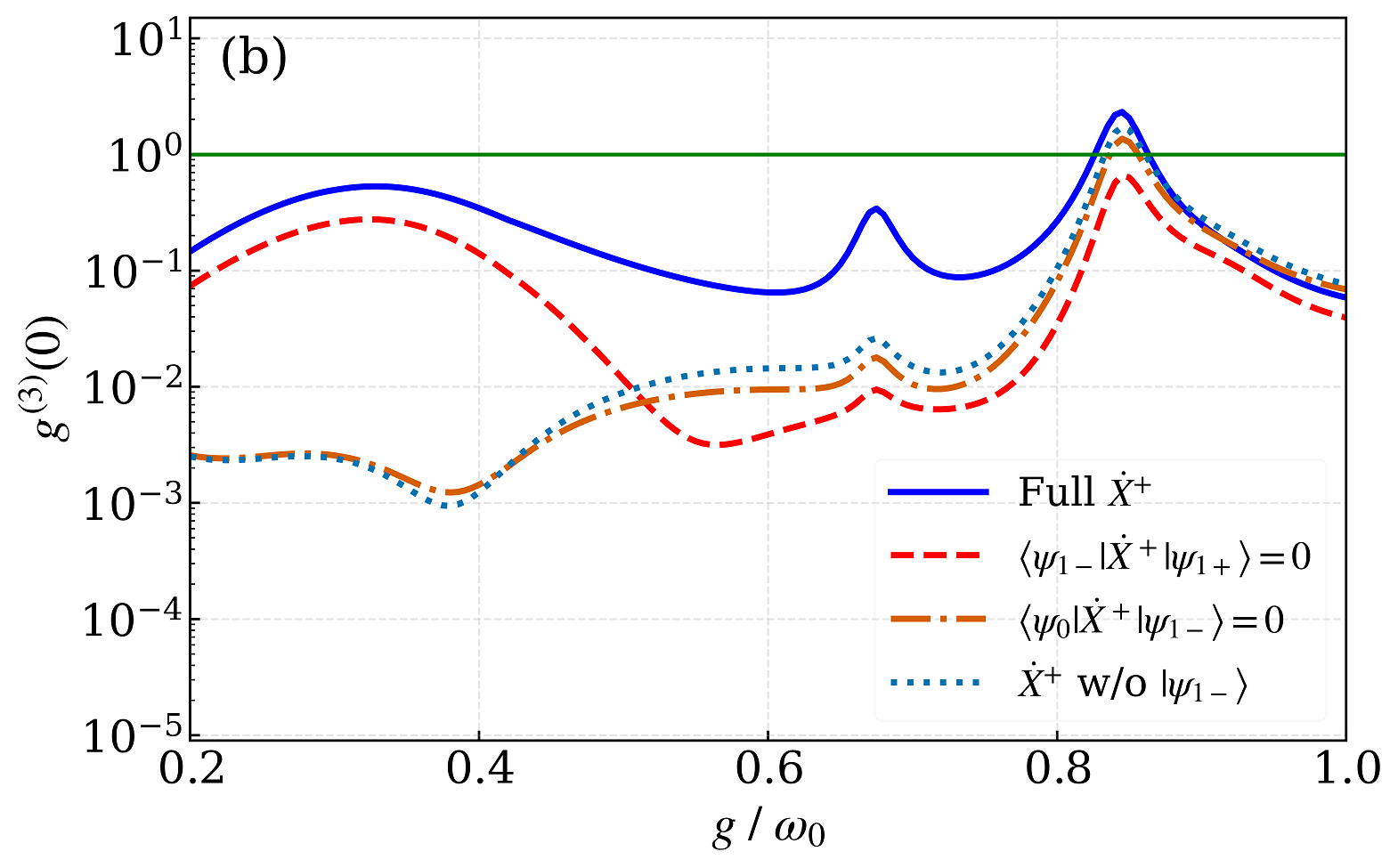}
\caption{{\sl Collapse of TPB in removal of output-field matrix element.} Equal-time correlators computed on the steady state obtained with every decay channel retained, with selected matrix elements of $\dot{X}^{+}$ removed.
(a)~$g^{(2)}(0)$ and (b)~$g^{(3)}(0)$ for the full operator (solid),
after zeroing $\langle\psi_{1-}\rvert\dot{X}^{+}\lvert\psi_{1+}\rangle$ (dashed),
after zeroing $\langle\psi_{0}\rvert\dot{X}^{+}\lvert\psi_{1-}\rangle$ (dash-dotted),
and after removing every matrix element that touches $\lvert\psi_{1-}\rangle$ (dotted).
\label{fig:xdot}}
\end{figure}

Figure~\ref{fig:xdot} compares the equal-time correlation functions obtained
from the full output operator (solid line) with those obtained after
selected matrix elements are removed (broken lines), with $g^{(2)}(0)$ in
panel (a) and $g^{(3)}(0)$ in panel (a). The full operator case reproduces
the result of Fig.~\ref{fig:equal} in the presence of the CD, fulfilling the
TPB conditions $g^{(2)}(0)>1$ and $g^{(3)}(0)<1$ over the coupling range in \eqref{eq:window}.
Setting $\langle \psi _{1-}|\dot{X}^{+}|\psi
_{1+}\rangle $ to zero (dashed), filtering $\langle \psi _{0}|\dot{X}^{+}|\psi _{1-}\rangle $ (dot-dashed),
or removing every matrix element of
$\dot{X}^{+}$ that involves $|\psi _{1-}\rangle $ (dotted), each case reduces
$g^{(2)}(0)$ from values of order $10^{1}$ to about $10^{-2}$ throughout
this range, so that the second-order correlation function overall falls
below unity, $g^{(2)}(0)<1$, which violates the TPB condition. Panel (b)
shows $g^{(3)}(0)$ for the same four calculations. In the same range $g^{(3)}(0)$
remains below unity for the full operator. In the other cases,
although the condition $g^{(3)}(0)<1$ is not essentially changed, the values
of $g^{(3)}(0)$ are reduced by one or two orders, indicating the sensitive
dependence of $g^{(3)}(0)$ on the matrix element of $\dot{X}^{+}$.

These comparisons show that the key factors in maintaining the TPB lie in
the two-step emission channel
\begin{equation}
\label{eq:rung}
|\psi_{1+}\rangle
\xrightarrow{\dot{X}^{+}}
|\psi_{1-}\rangle
\xrightarrow{\dot{X}^{+}}
|\psi_{0}\rangle.
\end{equation}
Absence of either matrix element in this channel is sufficient to destroy
the TPB. Both matrix elements of the channel in~\eqref{eq:rung} are
therefore required.

The other emission channels involving higher levels, such as
\begin{equation}
\label{eq:rung2}
|\psi_{2+}\rangle
\xrightarrow{\dot{X}^{+}}
|\psi_{1+}\rangle
\xrightarrow{\dot{X}^{+}}
|\psi_{0}\rangle,
\end{equation}
may also play some unnegligible role. Although setting these higher-level matrices does not change the profile of $g^{(2)}(0)$ [see Fig.~\ref{fig-g2g3-higher-Xij-off}(a) in Appendix~\ref{app-g2g3-High-Mij-off}], the order of $g^{(3)}(0)$ may be reduced [see Fig.~\ref{fig-g2g3-higher-Xij-off}(b) in Appendix~\ref{app-g2g3-High-Mij-off}].
In fact, setting $\langle \psi _{1+}|\dot{X}^{+}|\psi _{2+}\rangle =0$ will lower the peak of $g^{(3)}(0)$ around $g/\omega_0\approx0.83$ more below unity than the other matrix elements in channel~\eqref{eq:rung}, thus changing the TPB upper boundary.

As analyzed in next subsection, these matrix elements actually denote the virtual processes of the output field (proportional to $\langle \psi _{j}|X|\psi _{k}\rangle$), which indicates that the TPB is determined by the virtual processes.

\subsection{Onset of equal-time TPB from the output matrix element}

The above results does not identify which of virtual processes sets the
edges of the TPB window in \eqref{eq:window} which actually mark the transitions of TPB. In this subsection we figure out the factors essentially responsible for the transitions of the TPB.

\subsubsection{Origin of lower edge (transition) of TPB}

\begin{figure}[t]
\centering
\includegraphics[width=0.88\linewidth]{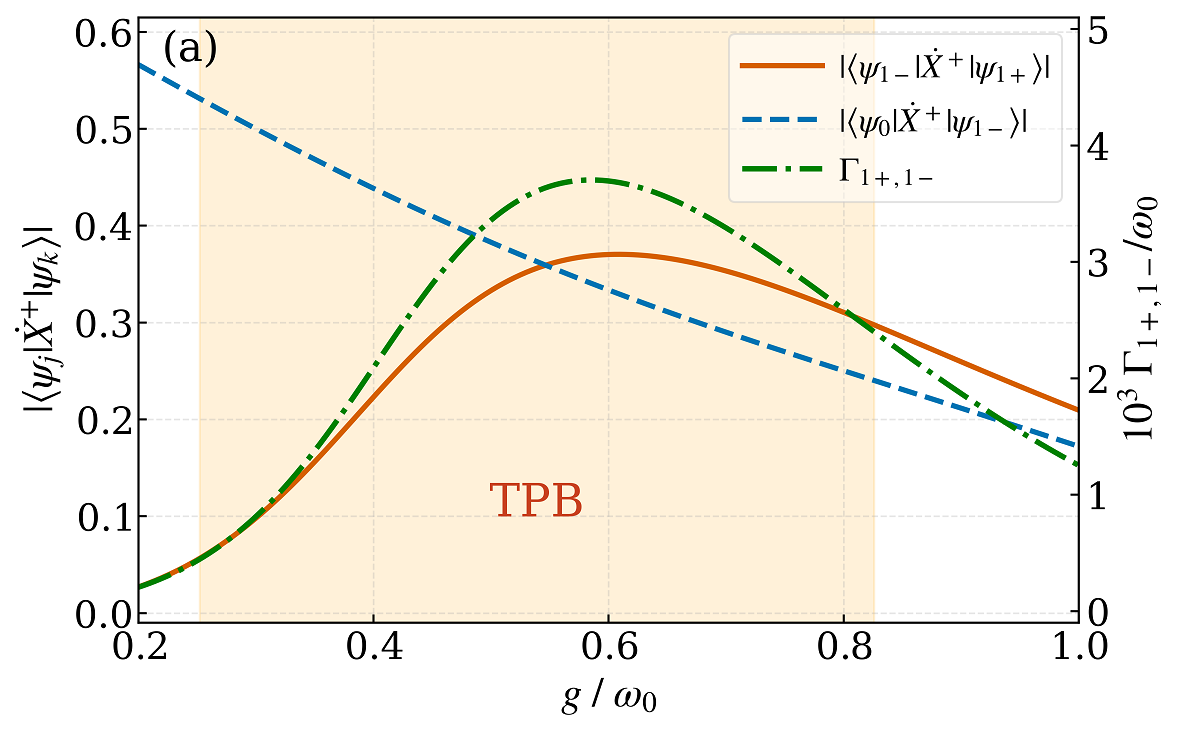}
\includegraphics[width=0.88\linewidth]{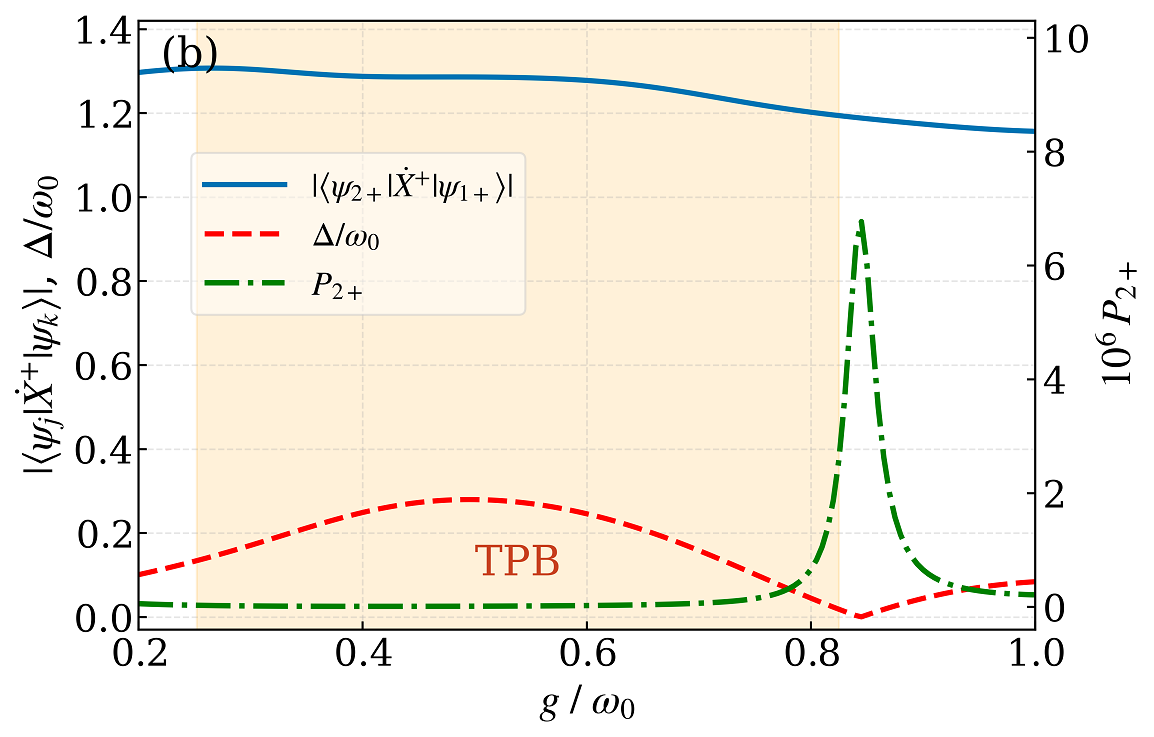}
\caption{{\sl Origins of the TPB edges (transitions).}
(a) Amplitudes of the two matrix elements which carry the virtual processes in the channel in \eqref{eq:rung}.
The shaded region is the TPB window in \eqref{eq:window}.
The lower edge of TPB around $g/\omega_0\approx0.27$ coincides with the rise of $\lvert\langle\psi_{1-}\rvert\dot{X}^{+}\lvert\psi_{1+}\rangle\rvert$ (solid line) and the decay transition rate $\Gamma_{1+,1-}$ (dot-dashed line). The former is reponsible for the lower TPB edge, while the latter is actually not.
(b) Matrix element $\lvert\langle\psi_{1+}\rvert\dot{X}^{+}\lvert\psi_{2+}\rangle\rvert$ (solid line), population $P_{2+}$ in state $|\psi_{2+}\rangle$ (dot-dashed) and high-level anharmonicity $\Delta= |E_{2+}+E_{0}-2E_{1+}| $ (dashed) in channel \eqref{eq:rung2}.  The upper edge at $g/\omega_0\approx0.83$ lies around the vanishing point of the anharmonicity $\Delta$. Here, the decay transition rates $\Gamma_{1+,1-}$ in (a) and $\Gamma_{2+,1+}$ in (b) are turned on; If they are switched off, the matrix elements are little affected, except that the population peak in (b) becomes higher.
}
\label{fig:xmat}
\end{figure}

Figure~\ref{fig:xmat} shows the amplitudes of the two matrix elements that
form the channel in~\eqref{eq:rung}. Here in the figure we see that the
amplitude of the matrix element $|\langle \psi _{0}|\dot{X}^{+}|\psi
_{1-}\rangle |$ (dashed line) is already large at $g/\omega _{0}=0.2$ and
decreases monotonously in passing through the TPB window in~\eqref{eq:window}.
Differently, the amplitude of the matrix element $|\langle \psi _{1-}|\dot{%
X}^{+}|\psi _{1+}\rangle |$ (solid line) is small in weak couplings and
rises around $g/\omega _{0}\approx 0.27$, the coupling at which $g^{(2)}(0)$
crosses unity. Therefore, the lower edge of the TPB follows the
opening of $|\langle \psi _{1-}|\dot{X}^{+}|\psi _{1+}\rangle |$, not $%
|\langle \psi _{0}|\dot{X}^{+}|\psi _{1-}\rangle |$ which is already open in
weaker couplings. This opening occurs at the same coupling as the onset of $%
\Gamma _{1+,1-}$ (dot-dashed line). The coincidence does not mean that the
decay transition rate $\Gamma _{1+,1-}$ causes the correlation functions.

In fact, the simultaneous onset of $|\langle \psi _{1-}|\dot{X}^{+}|\psi _{1+}\rangle
|$ and $\Gamma _{1+,1-}$ is a consequence of shared selection rules rather
than a causal relation. Actually both the two quantities are controlled by the
matrix element $\langle \psi _{1-}|(a-a^{\dagger })|\psi _{1+}\rangle $.
With the quadrature defined by $X=-i(a-a^{\dagger })$, the matrix element of
$X$ between the two SPDSs, $\langle \psi _{1-}|X|\psi _{1+}\rangle $, is
proportional to $\langle \psi _{1-}|(a-a^{\dagger })|\psi _{1+}\rangle $ which in principle is non-vanishing in the broken the parity at
the coupling mixing angle $\theta =0.3\pi $.
From the definition of the positive-frequency component of the output field,
Eq.~\eqref{eq:Xdot}, the output-field matrix element acquires an additional
energy-difference factor,
\begin{equation}
\langle \psi _{1-}|\dot{X}^{+}|\psi _{1+}\rangle \propto \Delta
_{1+,1-}\,\langle \psi _{1-}|X|\psi _{1+}\rangle .
\end{equation}%
On the other hand, the transition rate in the dressed master equation, Eq.~%
\eqref{eq:t10}, is quadratic in $\langle \psi _{1-}|(a-a^{\dagger })|\psi
_{1+}\rangle $,
\begin{equation}
\Gamma _{1+,1-}\propto |\Delta _{1+,1-}|\,|\langle \psi _{1-}|(a-a^{\dagger
})|\psi _{1+}\rangle |^{2}.
\end{equation}%
Consequently, the two quantities open at the same coupling strength, once $
\langle \psi _{1-}|(a-a^{\dagger })|\psi _{1+}\rangle $ rises~\cite{Han2026WeakTPB},
yet they play distinct roles: the transition rate $\Gamma _{1+,1-}$ governs
dissipative population transfer, whereas the matrix element of $\dot{X}^{+}$
enters the equal-time correlators directly.
The former is a real process which results in real distribution of population,
while the latter is in virtual processes in the sense that it is in the intermediate steps in connecting two states and it can be still happening even if there is no real expectation of population.

The TPB is therefore determined by the virtual processes carried by the matrix elements of the output
field $\dot{X}^{+}$, and does not require $\Gamma _{1+,1-}$ or the
dissipative population of $|\psi _{1-}\rangle $.

\subsubsection{Origin of upper edge (transition) of TPB}

The origin of the upper edge (transition) of the TPB is neither associated with the CD, as indicated by the unrelatedness between the decay transition rate (dot-dahed) and the TPB upper edge in Fig.\ref{fig:xmat}(a). Although correlation with the matrix element $\langle \psi _{1-}|\dot{X}^{+}|\psi _{1+}\rangle$ is not present either,
upper edge may be essentially associated with the higher-level virtual processes. Indeed, the matrix element $\langle \psi _{1+}|\dot{X}^{+}|\psi _{2+}\rangle$ [solid line in Fig.~\ref{fig:xmat}(b)] has an amplitude even larger than those of the lower levels in Fig.~\ref{fig:xmat}(a). However, the high-level anharmonicity $\Delta= |E_{2+}+E_{0}-2E_{1+}| $ [dashed line in Fig.~\ref{fig:xmat}(b)] in channel~\eqref{eq:rung2} deactivates its contribution due to the vanishing population in $|\psi _{2+}\rangle$ [dot-dashed line in Fig.\ref{fig:xmat}(b)], except in the vicinity of the TPB upper edge where the population has a peak due to the resonance driving indirectly from
$|\psi _{1+}\rangle$ to $|\psi _{2+}\rangle$ in vanishing anharmonicity. The enhanced contribution of $\langle \psi _{1+}|\dot{X}^{+}|\psi _{2+}\rangle$ by the peaked population raises the values of $g^{(3)}(0)$ with a peak above unity and ruins the TPB, leading to the upper edge of the TPB window.

At this point, one may wonder about the relevance of the CD in higher levels. We confirm that this upper edge (transition) of TPB is still not associated with the CD in higher levels. This can be observed from Fig.~\ref{fig-g2g3-remove-42-decay} in Appendix~\ref{app-g2g3-42decay-off}, where we see that $g^{(2)}(0)$ and $g^{(3)}(0)$ are little affected, either turning on or switching off the higher-level decay transition rate, and the TPB window remains intact.

\section{Conclusions}
\label{sec:conclusions}

We have investigated the origin of the two-photon blockade (TPB) in the ultrastrong-coupling regime (UCR) via a generalized quantum Rabi model. While the TPB in the UCR has been attributed to the cascade decay (CD), we unveiled an unconventional picture that the CD is actually dispensable to the occurrence of TPB.

By completely and continuously turning off the decay transition rate in the CD, we found that the TPB is almost unaffected both in the blockading degree and the coupling window. Indeed, in the removal of the decay transition rate, the second-order and third-order equal-time correlation functions remain nearly the same, which indicates that the two-photon bunching and the three-photon antibunching persist. Note the growing of population in the lower SPDS is the fingerprint for the opening of the CD, which has been conventionally associated with the occurrence of the TPB. However, we demonstrated  that the TPB is still present even the lower SPDS population is vanishing and flat throughout the TPB transition. Besides the nearly unaffected correlation functions, both the boundaries of the TPB also remain almost unmoved in this process. Such a disassociation of the CD and the TPB is also found in the delay-time correlation functions, where we showed the fulfilled criteria of delay-time TPB are not influenced by the removal of the decay transition rate either.

Furthermore, we have revealed that the virtual processes carried by the output matrix elements finally determine the TPB. In removal of selected output matrix elements, the TPB are completely destroyed due to the dramatic reductions of the correlation functions.  We showed that the lower edge (transition) of TPB is essentially associated with the output matrix element. We found that the conventional association of growing decay transition rate and the onset of TPB  is a consequence of shared selection rules with the output matrix elements rather than a causal relation. The upper edge (transiiton) of TPB turns out to be associated with the high-level
anharmonicity which closes around the upper edge and raises the contribution of higher-level output matrix elements via resonance driving.

Our analysis gains a deeper insight into the essence and formation of the TPB in the UCR. The disassociation of the TPB with the CD may also provide useful hints for exploring appropriate environmental situations in generating the TPB as well as for investigating the role of the CD in extraction and manipulation of quantum information.

\begin{acknowledgments}
This work was supported by the National Natural Science Foundation of China (Grants No. 12474358 and No. 12247101).
\end{acknowledgments}

\appendix

\section{Equal-time TPB without dephasing}
\label{app:dephasing}

In the main text a typical weak dressed-state dephasing rate $\gamma_{\mathrm{deph}}=5\times10^{-3}\omega_{0}$ is included in all figures. This dephasing rate is absent from the master equation of Ref.~\cite{Ma2026PRL-Strong-2PB} and is added in the present work to examine the robustness of the reported features under a realistic pure-dephasing channel. Since the analysis on the central claim of the present work---that equal-time TPB survives the removal of $\Gamma_{1+,1-}$--- is carried out with dephasing in the main text, it is necessary to verify that the claim does not depend on the presence of this additional dephasing rate.

\begin{figure}[!tbp]
\centering
\includegraphics[width=0.88\linewidth]{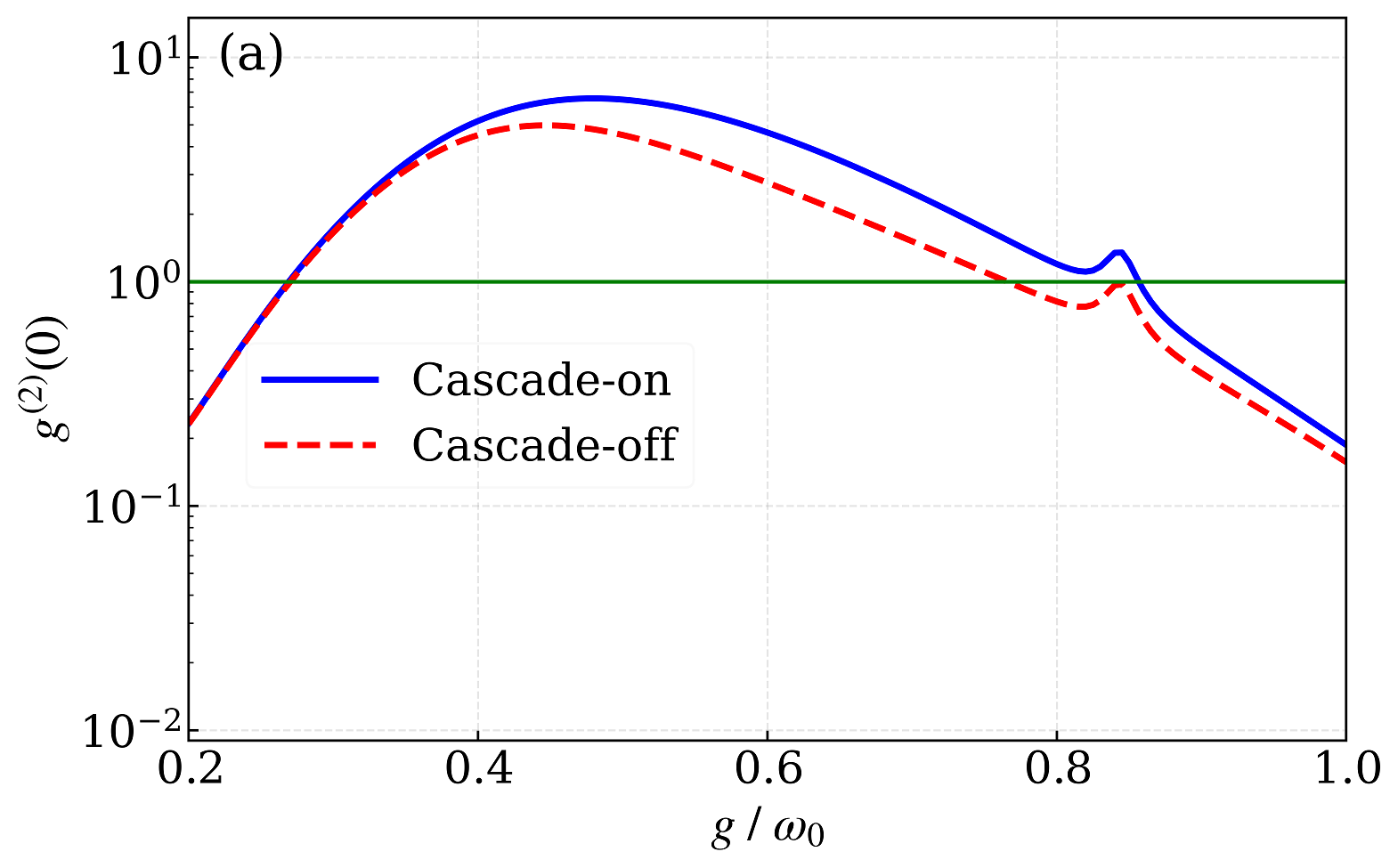}
\includegraphics[width=0.88\linewidth]{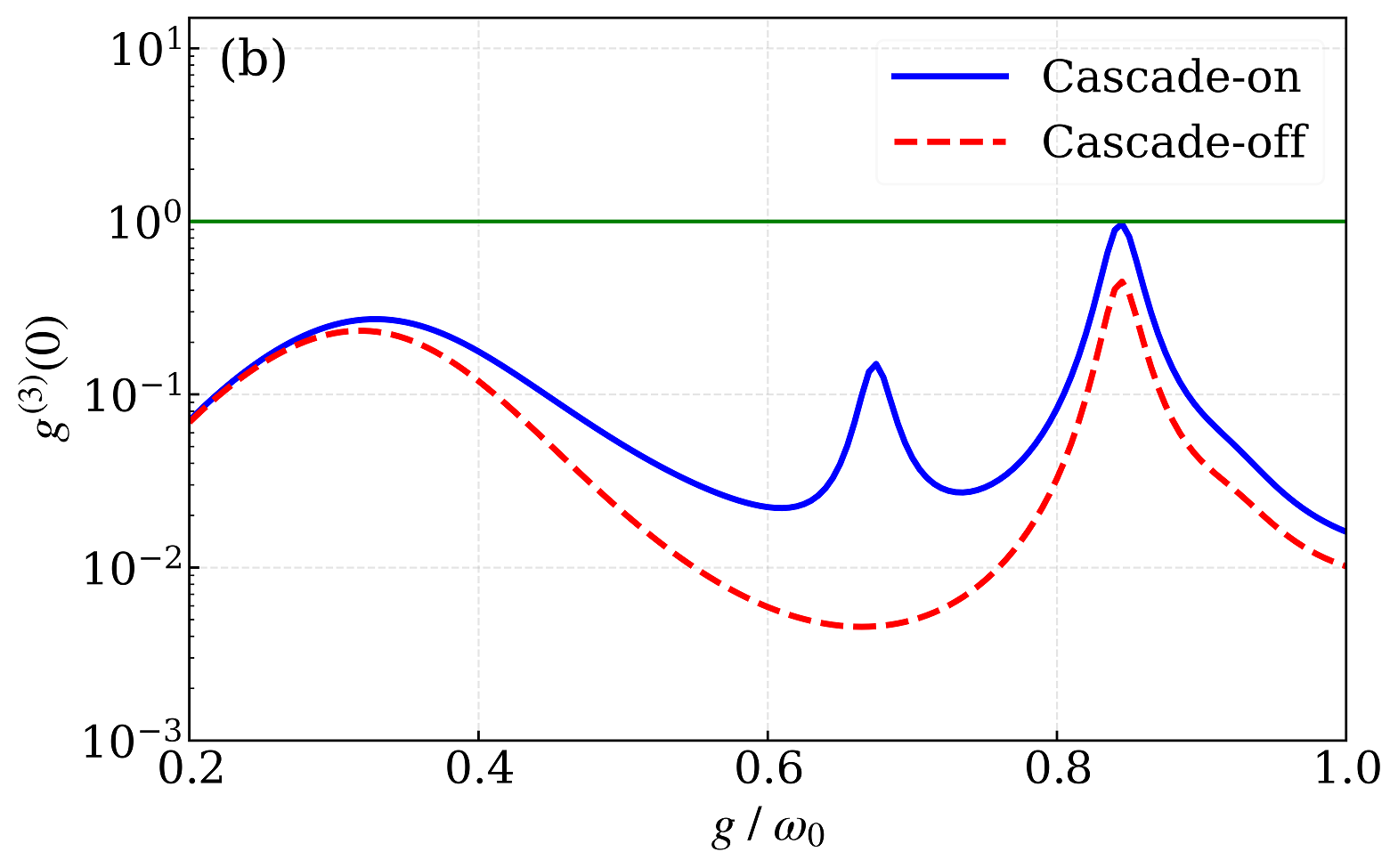}
\caption{{\sl Unaffected TPB in removal the decay rate $\Gamma_{1+,1-}$ in the absence of dephasing ($\gamma_{\rm deph}=0$).} Equal-time correlation functions $g^{(2)}(0)$ (a) and $g^{(3)}(0)$ (b) with $\Gamma_{1+,1-}$ retained (solid line) and removed (dashed line) at $\gamma_{\mathrm{deph}}=0$, for the same parameters as Fig.~\ref{fig:equal}.
}
\label{fig:app-equal}
\end{figure}

To that end, the equal-time scans of Sec.~\ref{sec:cascade} are repeated here with $\gamma_{\mathrm{deph}}=0$, while other parameters are held at the values given in Sec.~\ref{sec:model}. The resulting correlation functions are shown in Fig.~\ref{fig:app-equal}. We see that in the absence of dephasing ($\gamma_{\mathrm{deph}}=0$), both with $\Gamma_{1+,1-}$ retained and with $\Gamma_{1+,1-}$ removed, the fulfilled TPB conditions $g^{(2)}(0)>1$ and $g^{(3)}(0)<1$ persist throughout the coupling window of Eq.~\eqref{eq:window}. From Fig.~\ref{fig:app-equal} we also see that the lower and upper edges of the TPB window remain essentially unchanged from those reported in the main text with $\gamma_{\mathrm{deph}}\neq 0$. Consequently, the persistence of equal-time TPB after the transition rate $\Gamma_{1+,1-}$ is removed (Sec.~\ref{sec:cascade}) is independent of the weak dressed-state dephasing.

The same conclusion applies for the results in Sec.~\ref{sec:xdot}. Indeed, the complementary test, performed in a steady state with all decay channels but in removal of selected matrix elements of $\dot{X}^{+}$ with $\gamma_{\mathrm{deph}}=0$, leads to results similar to Sec.~\ref{sec:xdot} with $\gamma_{\mathrm{deph}}\neq 0$. Therefore, the disappearance of the blockade upon removal of selected matrix elements of $\dot{X}^{+}$ likewise cannot be attributed to the presence of dephasing.

\begin{figure}[!t]
\centering
\includegraphics[width=0.88\columnwidth]{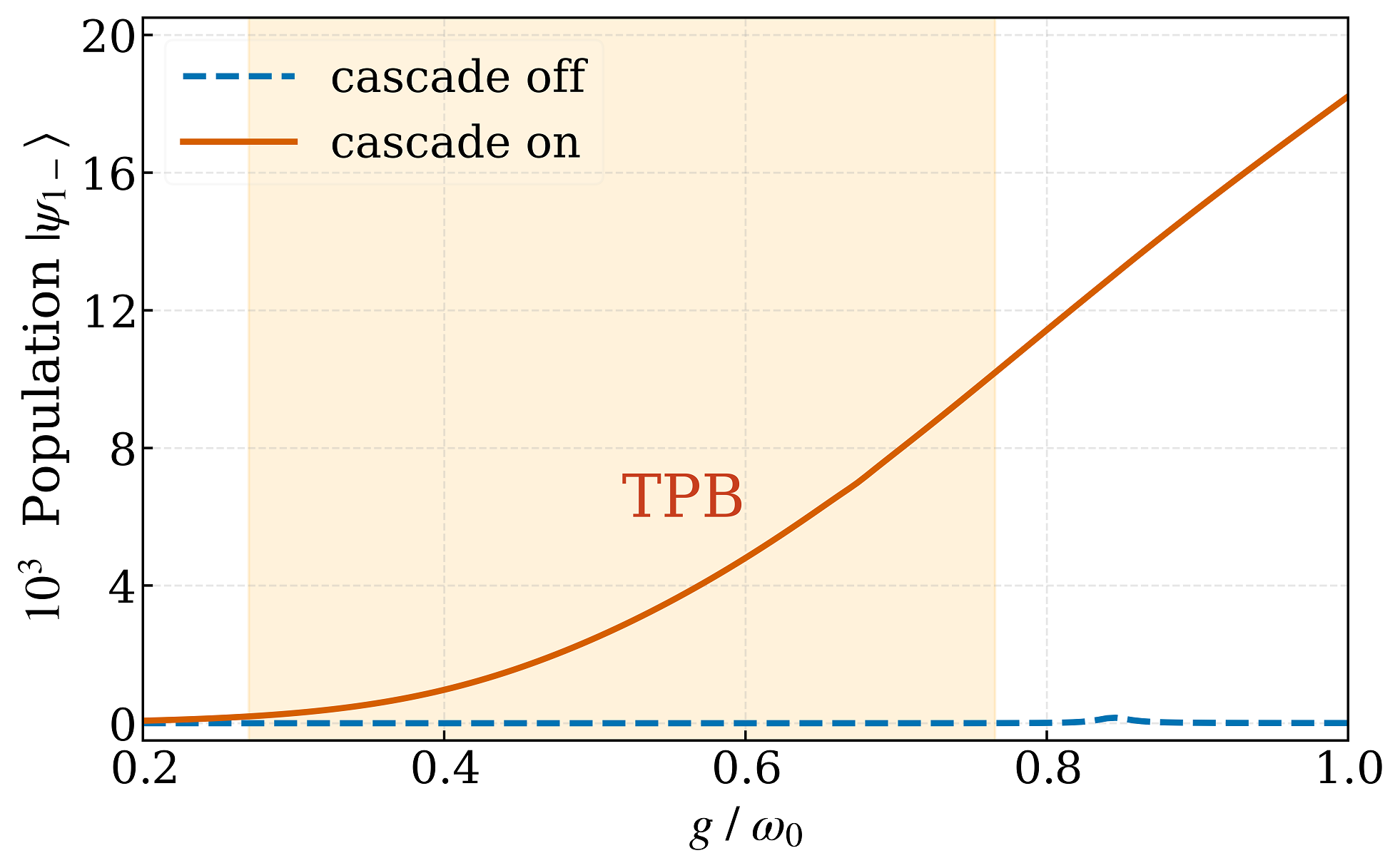}
\caption{Steady-state population in $\lvert\psi_{1-}\rangle$ at $\gamma_{\rm deph}=0$, with $\Gamma_{1+,1-}$ retained (solid) $\Gamma_{1+,1-}$ removed (dashed) for the same other parameters as Fig.~\ref{fig:popmu}(a).  The shaded region is the TPB window in Eq.~\eqref{eq:window}.
\label{fig:pop-deph}}
\end{figure}

\begin{figure}[!t]
	\centering
	\includegraphics[width=0.88\linewidth]{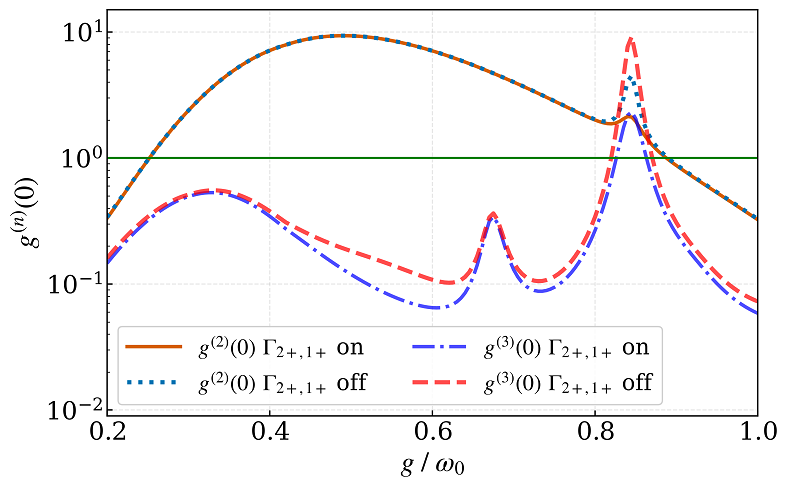}
	\caption{Almost unaffected correlation functions $g^{(2,3)}(0)$ and maintained TPB in removal of $\Gamma _{2+,1+}$.}
\label{fig-g2g3-remove-42-decay}
\end{figure}
\begin{figure}[!thbp]
	\centering
	\includegraphics[width=0.88\linewidth]{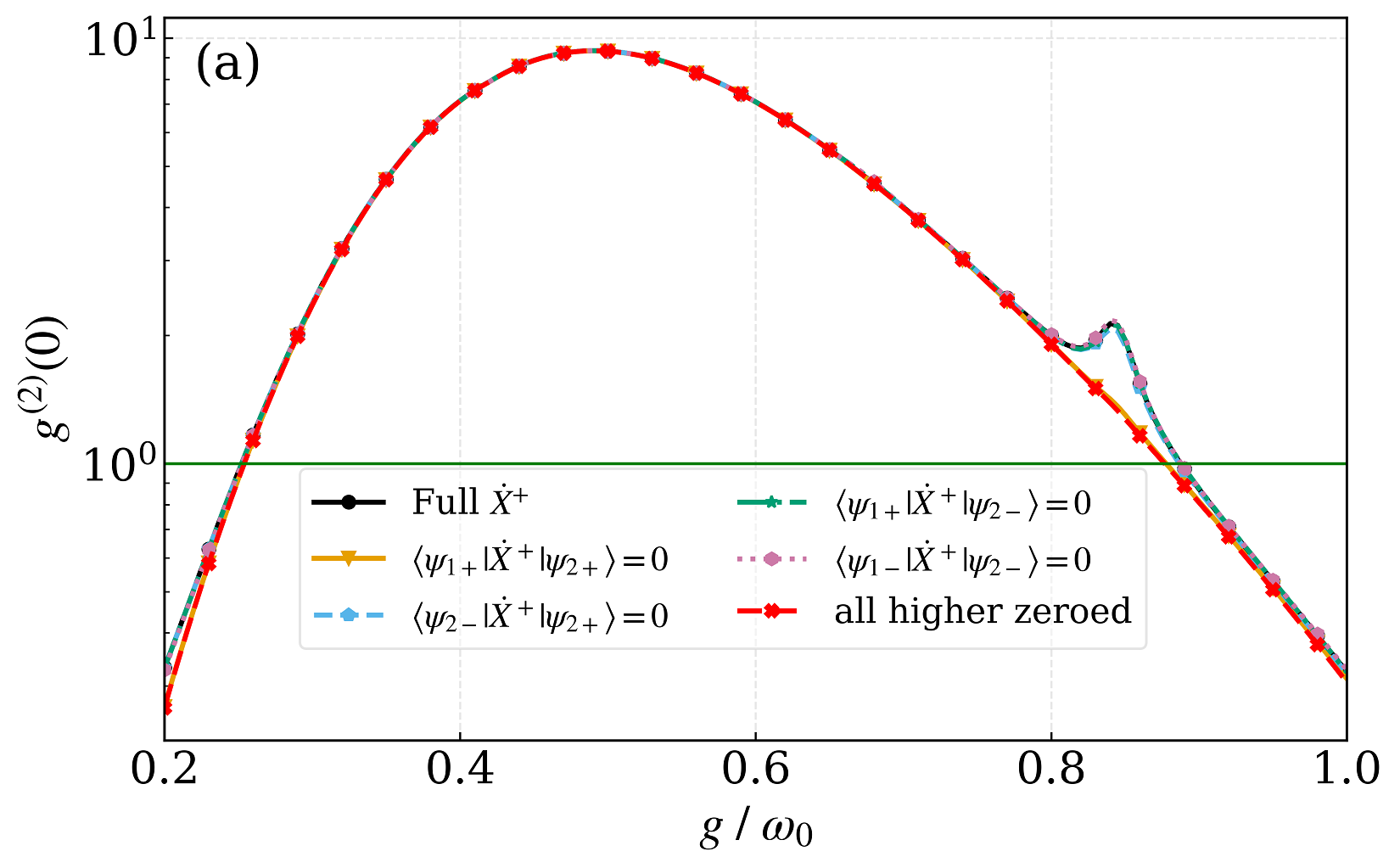}
	\includegraphics[width=0.88\linewidth]{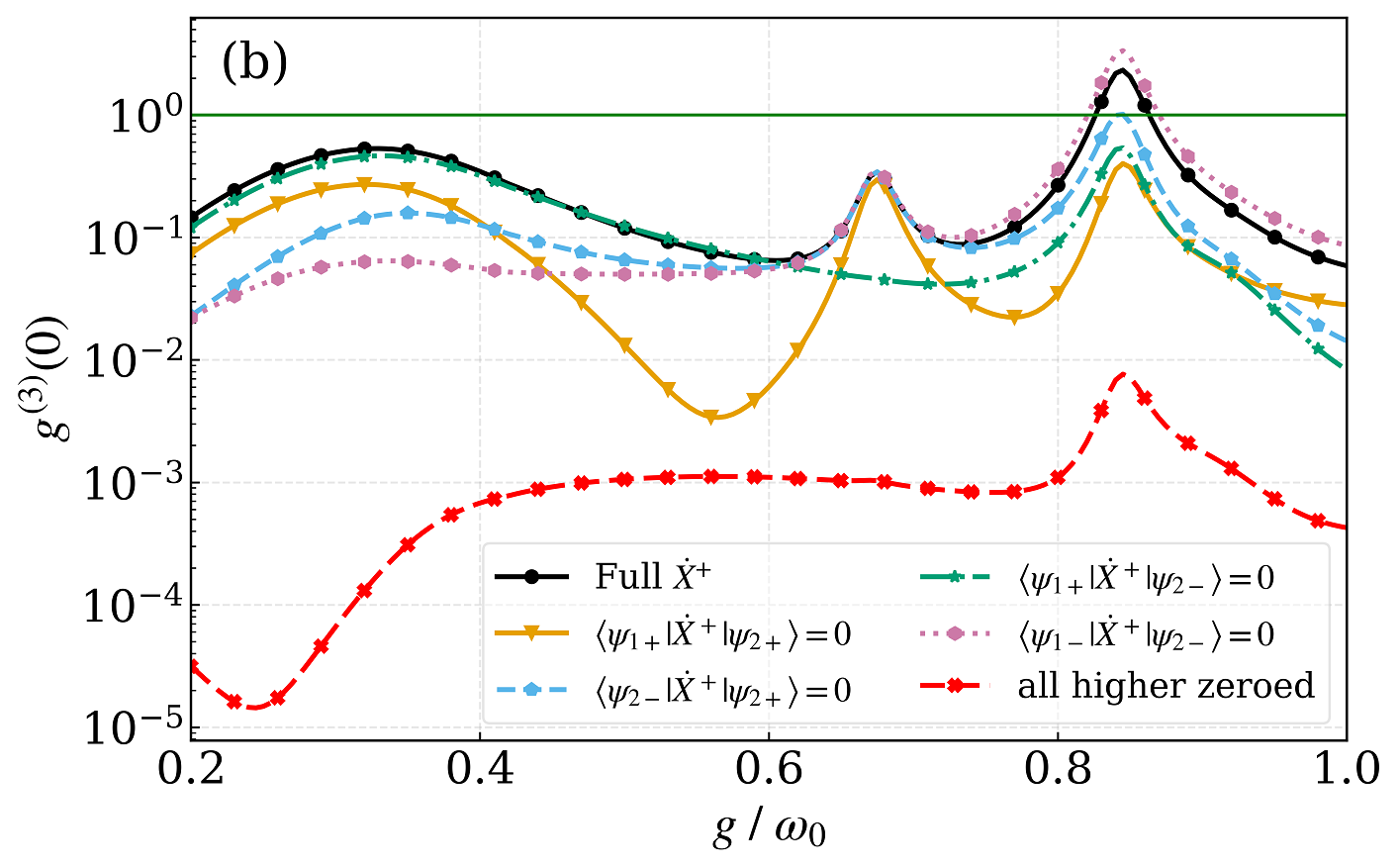}
	\caption{Nearly unaffected $g^{(2)}(0)$ (a) and reduced $g^{(3)}(0)$ (b) in removal of higher-level matrix elements.}
\label{fig-g2g3-higher-Xij-off}
\end{figure}

\section{$\lvert\psi_{1-}\rangle$ population without dephasing}
\label{app:Pdephasing}

Parallel to the correlation functions in the absence of dephasing in Appendix~\ref{app:dephasing}, here in this Appendix we also perform a check for the steady-state population $P_{1-}$ of the lower SPDS $\lvert\psi_{1-}\rangle$, as obtained at $\gamma_{\mathrm{deph}}=0$ and shown in Fig.~\ref{fig:pop-deph}, with the other parameters the same as Fig.~\ref{fig:popmu}(a).

When $\Gamma_{1+,1-}$ is retained (solid line), $P_{1-}$ grows when going through the TPB window in Eq.~\eqref{eq:window}, reproducing the behavior reported in Ref.~\cite{Ma2026PRL-Strong-2PB} and in Fig.~\ref{fig:popmu}(a) of the main text. When the same rate is removed (dashed line), the population collapses and remains negligible throughout the entire window. These behaviors are the same as Fig.~\ref{fig:popmu} in the presence of dephasing. The collapse is therefore not an artifact of the weak dephasing included in the main-text calculations.

Together with the result in Appendix~\ref{app:dephasing}, we establish that the central finding in the main text on the disassociation between the TPB and the CD also holds in the absence of dephasing. Indeed, in removing the dephasing, equal-time TPB continues to satisfy the criteria in Eq.~\eqref{eq:2pb} after $\Gamma_{1+,1-}$ is removed, and the population of $\lvert\psi_{1-}\rangle$, which is unconventionally believed to be associated with the TPB, continues to collapse, whether or not a weak dressed-state dephasing is present. The results therefore do not rely on the additional dephasing channel that was included in the figures of the main text.

\section{Correlation functions and unaffected TPB in removed $\Gamma _{2+,1+}$}
\label{app-g2g3-42decay-off}

In the main text, as discussed with Fig.~\ref{fig:xmat}(b), extracting the origin of the upper edge (transition) of the TPB involves the higher level $|\psi _{1+}\rangle$ which can have a peak of population due to the resonance effect in driving with vanishing high-level anharmonicity $\Delta$ within the channel~\eqref{eq:rung2}. One may wonder about the relevance of the CD in this channel. Here in Fig.~\ref{fig-g2g3-remove-42-decay} we show the correlation function $g^{(2)}(0)$ and $g^{(3)}(0)$ in removal of the corresponding decay transition rate $\Gamma _{2+,1+}$. We see that the correlation functions have no essential change with $\Gamma _{2+,1+}$ retained or $\Gamma _{2+,1+}$ removed. There are some variations around the peak at $g/\omega_0\approx0.83$, however the relative status with respect to unity is not reversed. Thus the TPB conditions and TPB window remains intact.
This result also indicates that the disassociation of the TPB and the CD may also apply for higher levels.

\section{Correlation functions in removal of higher-level output-field matrix elements}
\label{app-g2g3-High-Mij-off}

In the main text, Section~\ref{sec:collapse-TPB-Mij} addresses the collapse of TPB in removal of selected output field matrix elements. The influence of higher-level matrix elements should be also examined.  Here in Fig.~\ref{fig-g2g3-higher-Xij-off} we show the correlation functions $g^{(2)}(0)$ [panel (a)] and $g^{(3)}(0)$ [panel (b)] with selected higher levels removed. We see that $g^{(2)}(0)$ is nearly unaffected in turning on or off these higher-level matrix elements, while the variations in $g^{(3)}(0)$ are not negligible, especially at the peak position around $g/\omega_0\approx 0.83$. In particular, removing the matrix elements $\langle \psi _{1+}|\dot{X}^{+}|\psi _{2+}\rangle$ and $\langle \psi _{1+}|\dot{X}^{+}|\psi _{2-}\rangle$ will lower the peak of $g^{(3)}(0)$ to be below unity, which will change the upper boundary of the TPB.

\bibliography{Refs-2026-11-7-TPB-no-cascade}

\end{document}